\documentclass[11pt,a4paper,oneside]{article}
\usepackage[T1]{fontenc}
\usepackage[utf8]{inputenc}
\usepackage[english]{babel}
\usepackage[margin=23.5mm,top=23.5mm,bottom=23mm,headheight=14pt,headsep=13pt,footskip=29pt]{geometry}
\usepackage{amsmath}
\usepackage{newtxtext,newtxmath}
\usepackage[scaled=.92]{helvet}
\usepackage{microtype,graphicx,booktabs,xcolor}
\usepackage{float,caption,placeins,needspace}
\usepackage{titlesec,fancyhdr}
\usepackage{cite}
\usepackage{hyperref}
\usepackage{bookmark}
\definecolor{ink}{HTML}{142F48}
\definecolor{link}{HTML}{155787}
\definecolor{muted}{HTML}{455B69}
\hypersetup{colorlinks=true,linkcolor=link,citecolor=link,urlcolor=link,
  bookmarksnumbered=true,bookmarksopen=true,bookmarksopenlevel=1,
  pdfdisplaydoctitle=true,
  pdftitle={Doppler-induced frequency anticorrelation and temporal extrabunching in holographic thermal light},
  pdfauthor={Wanting Hou, Wei Liu, Jun Xiong, Zhiyuan Ye}}
\newcommand{\mean}[1]{\left\langle #1\right\rangle}
\newcommand{\ii}{\mathrm{i}}
\newcommand{\ee}{\mathrm{e}}
\newcommand{\dd}{\mathrm{d}}

\titleformat{\section}{\large\bfseries\color{ink}}{\thesection}{.65em}{}
\titleformat{\subsection}{\normalsize\bfseries\color{ink}}{\thesubsection}{.6em}{}
\titleformat{\paragraph}[runin]{\normalfont\normalsize\bfseries}{}{0pt}{}
\titlespacing*{\section}{0pt}{15pt plus 3pt minus 2pt}{6pt}
\titlespacing*{\subsection}{0pt}{10pt plus 2pt minus 2pt}{4pt}
\titlespacing*{\paragraph}{0pt}{7pt plus 1.5pt minus 1pt}{.55em}
\newcommand{\runningtitle}{Frequency anticorrelation and temporal extrabunching}
\title{Doppler-induced frequency anticorrelation and\\
       temporal extrabunching in holographic thermal light}
\author{Wanting Hou\textsuperscript{1,2},\quad Wei Liu\textsuperscript{1},\quad
        Jun Xiong\textsuperscript{2},\quad and Zhiyuan Ye\textsuperscript{1,*}}
\date{}
\makeatletter
\renewcommand{\maketitle}{%
  \thispagestyle{plain}
  \begingroup\centering
    {\fontsize{19}{22.4}\selectfont\bfseries\color{ink}\@title\par}
    \vspace{15pt}
    {\large\@author\par}
    \vspace{9pt}
    {\small
    \textsuperscript{1}Department of Physics, Faculty of Arts and Sciences, Beijing Normal University,\\
    Zhuhai 519087, China\par\vspace{3pt}
    \textsuperscript{2}School of Physics and Astronomy, Applied Optics Beijing Area Major Laboratory,\\
    Beijing Normal University, Beijing 100875, China\par
    \vspace{5pt}
    \textsuperscript{*}Corresponding author: \href{mailto:yezy@bnu.edu.cn}{yezy@bnu.edu.cn}\par}
  \endgroup}
\makeatother
\renewenvironment{abstract}
  {\par\vspace{17pt}{\color{muted}\hrule height .35pt}\vspace{10pt}
   \small\noindent\textbf{Abstract.}\enspace\ignorespaces}
  {\par\vspace{10pt}{\color{muted}\hrule height .35pt}}
\begin{document}
\linespread{1.00}\selectfont
\pdfbookmark[0]{Main text}{maintext}
\maketitle
\setlength{\abovedisplayskip}{8pt plus 2pt minus 3pt}
\setlength{\belowdisplayskip}{8pt plus 2pt minus 3pt}
\setlength{\abovedisplayshortskip}{3pt plus 2pt}
\setlength{\belowdisplayshortskip}{5pt plus 2pt minus 2pt}
\begin{abstract}
Holographic thermal light consists of two conjugate speckle fields produced by illuminating a moving random hologram with a laser. We show that transverse-momentum anticorrelation has a frequency counterpart and spatial extrabunching a temporal one. The mechanical motion used to generate speckle fluctuations also induces opposite Doppler shifts. At mirror positions, a blueshifted component brightens and fades with a component shifted equally far to the red. Recombining the fields reveals temporal extrabunching at zero delay and oscillations at the Doppler beat frequency. Pseudothermal light from a moving diffuser shows Doppler broadening without this anticorrelation.
\end{abstract}
\par\bigskip
\noindent In spontaneous parametric down-conversion (SPDC) with a monochromatic pump, the signal and idler frequencies are anticorrelated because their sum equals the pump frequency~\cite{baek09,maclean}. In thermal light, frequency-resolved Hanbury Brown--Twiss (HBT) measurements~\cite{hbt,morgan} found bunching within each of two neon lines but no detectable peak between them~\cite{ferrantini25}. For pseudothermal light from a moving diffuser, appreciable spatial correlations are generally confined to neighboring wavelengths~\cite{yelearned,shuinfrared}.

Replacing the diffuser with a random hologram extends the range of wavelengths over which speckles remain correlated. Ye \emph{et al.} generated holographic thermal light by illuminating a rotating array of equal-period gratings with random fringe phases~\cite{ye}. The $\pm1$st orders are conjugate speckle fields, each exhibiting thermal bunching. Their correlations in position, transverse momentum, and orbital angular momentum resemble those of photon pairs from SPDC~\cite{howell,mair} or spontaneous four-wave mixing (SFWM)~\cite{leecold,chenoam}. The analogy extends to extrabunching [$g^{(2)}(0)>2$], predicted for two-photon emission by McNeil and Walls in 1975~\cite{mcneil75}. Boitier \emph{et al.} measured $g^{(2)}(0)\simeq3$ in bright SPDC twin beams~\cite{boitier} and reproduced the peak with a classical stochastic model~\cite{boitier13}. Ding \emph{et al.} observed the spatial counterpart in holographic thermal light by using image inversion to superpose opposite far-field points of the two orders~\cite{dingmz}.

Holographic thermal light thus provides a classical platform for quantum-inspired studies of photon-pair correlations. Previously observed spatial correlations between widely separated colors relied on multicolor illumination~\cite{ye2026}. It remained unclear whether the two orders could exhibit frequency anticorrelation under monochromatic illumination. Here we revisit the motion used to generate speckle fluctuations. Translation maps opposite transverse momenta to opposite Doppler shifts~\cite{huggins1868,li2016doppler,zhai2023doppler,wan2025doppler,gao2025doppler}. The conjugate fields thus exhibit frequency anticorrelation. The paired frequencies sum to twice the laser frequency, as in single-pump SFWM, although the mechanical shifts are much smaller. Recombining the orders reveals the temporal counterpart of spatial extrabunching. The autocorrelation of one output and the cross correlation between outputs oscillate out of phase at the Doppler beat frequency.

\begin{figure}[htbp]
\centering\includegraphics[width=.752\linewidth]{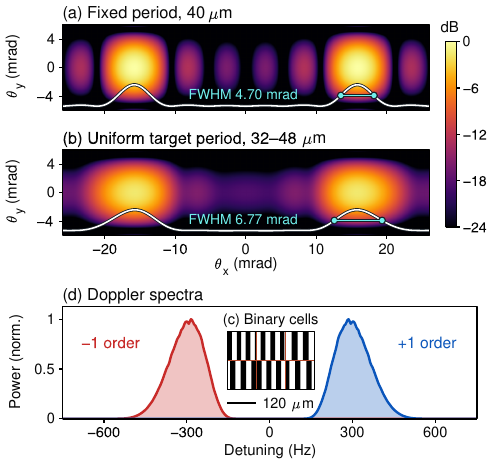}
\captionsetup{width=.93\linewidth}
\caption{Mean far fields for (a) fixed and (b) random periods, with 0~dB at the peak of (a). White curves show individually normalized profiles at $\theta_y=0$. (c) Binary cells. (d) Mean spectra of the $-1$ (red) and $+1$ (blue) orders.}
\label{fig:mask}
\end{figure}

As in scheme~I of Ref.~\cite{ye}, the grating lines run along the $y$ axis. In each cell $n$ we now randomize both the period $d_{p,n}$ and the fringe phase $\phi_n$. We draw them independently and uniformly from $[32,48]~\mu$m and $[0,2\pi)$, respectively. The $80\times64$ array has $120~\mu$m square cells with binary phase levels $0$ and $\pi$ on a $2~\mu$m grid. At $\lambda=633$~nm, randomizing the periods broadens the horizontal full width at half maximum of each first order from 4.70 to 6.77~mrad relative to a $40~\mu$m grating [Fig.~\ref{fig:mask}(a)--(c)].

The entire array translates along $x$ with velocity $v(t)=\dot X(t)$, where $X(t)$ is its displacement. A Fourier component of the hologram at spatial angular frequency $k_x$ acquires the phase $-k_x X(t)$ and hence the instantaneous optical detuning $k_xv(t)/(2\pi)$. This is the moving-grating mechanism of acousto-optic frequency shifting~\cite{ramannath,cummins1963,suzukihioki1967}. The first orders of cell $n$ have $k_x=\pm2\pi/d_{p,n}$. Their nominal detunings $\pm v(t)/d_{p,n}$ have opposite signs even for a fixed period. Figure~\ref{fig:mask}(d) shows the mean power spectra of the two first orders over a 256-ms scan in which the hologram speed increases linearly from 5.6 to 18.4~mm/s. For grating periods of 32--48~$\mu$m, the nominal first-order shifts thus range from 117 to 575~Hz on either side of the laser frequency $\nu_0$. The Hann window used in the spectral analysis suppresses contributions from both ends of the scan, concentrating most of the spectral power near detunings of $\pm300$~Hz.

Mirror symmetry of two mean spectra alone does not establish frequency anticorrelation. To track fluctuations, we take the laser as phase reference and write the far-field envelope at transverse wave vector $\mathbf q$ as
\begin{equation}
 E(\mathbf q,t)=\int E_r(\mathbf r_0)t_H(\mathbf r_0-X(t)\hat{\mathbf x})
 \,\mathrm{e}^{-\mathrm{i}\mathbf q\cdot\mathbf r_0}\,\mathrm{d}^2r_0,
 \label{eq:beam}
\end{equation}
where $\mathbf r_0$ denotes a transverse coordinate in the hologram's source plane. At normal incidence, the Gaussian waist field $E_r$ is real, as is the transmittance $t_H=\pm1$ of the binary phase hologram. Hence $E(-\mathbf q,t)=E^*(\mathbf q,t)$ for any common displacement $X(t)$.

Under uniform illumination of the entire hologram, a fixed observation direction selects a single Doppler shift at constant velocity, even when the grating periods are random. In practice, finite illumination and collection apertures allow different Doppler-shifted components to contribute to the detected field. A varying translation speed further broadens the spectrum. Despite this broadening, the two fields remain conjugate at mirror-matched positions (Secs.~\ref{sec:field-moments} and~\ref{sec:spot}).

Let $A_j(\mathbf q)$ describe the complex amplitude weighting of the collected mode in arm $j$. Projecting onto mirror modes $A_2(\mathbf q)=A_1^*(-\mathbf q)$ gives
\begin{equation}
 \mathcal E_j(t)=\int A_j^*(\mathbf q)E(\mathbf q,t)\,\mathrm{d}^2q,\qquad
 \mathcal E_2(t)=\mathcal E_1^*(t).
 \label{eq:mode}
\end{equation}
The fixed phase sum in Eq.~(\ref{eq:mode}) refers to the two envelopes relative to the laser. In particular, any phase accumulated as the hologram moves enters the two envelopes with opposite signs.

\begin{figure}[htbp]
\centering
\includegraphics[width=.74\linewidth]{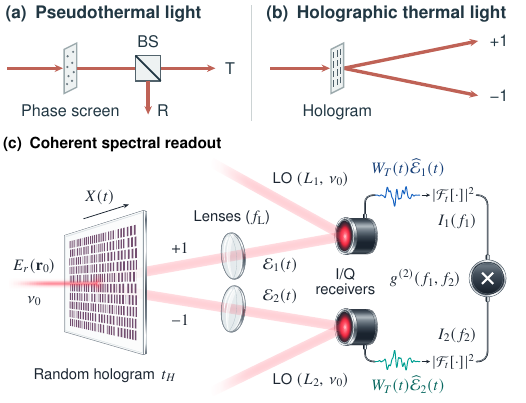}
\captionsetup{width=.88\linewidth}
\caption{Schematic diagram of the two pseudothermal sources (a,b) and the approach of coherent spectral readout (c).}
\label{fig:setup}
\end{figure}

A moving random phase screen also produces Doppler broadening~\cite{estes,leader77}. To isolate the role of conjugacy, we simulate both sources under identical illumination and motion. Each $12~\mu$m square patch of the screen has an independent phase uniform on $[0,2\pi)$. A beam splitter divides the scattered field [Fig.~\ref{fig:setup}(a)]. For this pseudothermal light we measure offsets from the optical axes after correcting for reflection parity. For holographic thermal light we use the two order centers [Fig.~\ref{fig:setup}(b)].
The lenses of focal length $f_{\rm L}$ in Fig.~\ref{fig:setup}(c) implement the Fourier transform in Eq.~(\ref{eq:beam}). An angular offset $\Delta\boldsymbol\theta$ maps to $\boldsymbol\rho\simeq f_{\rm L}\Delta\boldsymbol\theta$ in the back focal plane.

Optical filters can select two bands for an HBT measurement~\cite{colored}. We simulate coherent detection~\cite{leclerc} to record both spectra in one scan. Each signal beats with a local oscillator (LO) of amplitude $L_j$ derived from the laser at $\nu_0$. Matching the signal and LO group delays cancels their common phase noise~\cite{richter,kantner} (Sec.~\ref{sec:linewidth-control}).

For real $L_j$, the four output powers of a $90^\circ$ optical hybrid~\cite{hybrid} give the envelope by subtraction,
\begin{equation}
 H_{j,\beta}=\tfrac14|\mathcal E_j+L_j\mathrm e^{\mathrm i\beta}|^2,\qquad
 \widehat{\mathcal E}_j=\frac{H_{j,0}-H_{j,\pi}+\mathrm i(H_{j,\pi/2}-H_{j,3\pi/2})}{L_j}.
\label{eq:hybrid}
\end{equation}
The four ports sample the beat term $(L_j/2)\operatorname{Re}[\mathcal E_j\mathrm e^{-\mathrm i\beta}]$ simultaneously at $\beta=0,\pi/2,\pi,3\pi/2$. Opposite-port subtraction isolates the in-phase and quadrature (I/Q) signals.
A single beat signal gives only $|f_j|$, whereas the sense of rotation in the I/Q plane distinguishes the sign of $f_j=\nu_j-\nu_0$. Applying the same real-valued Hann window $W_T(t)$ to the two conjugate fields in Eq.~(\ref{eq:mode}), we obtain
\begin{equation}
 F_j(f)=\int W_T(t)\widehat{\mathcal E}_j(t)\mathrm{e}^{\mathrm{i}2\pi ft}\,\mathrm{d}t,
 \qquad F_2(-f)=F_1^*(f).
 \label{eq:pair}
\end{equation}
Complex conjugation reverses the sign of the Fourier frequency. Thus the spectral powers $I_j(f)=|F_j(f)|^2$ obey $I_2(-f)=I_1(f)$ in every scan, even when the speed varies. To test this pairing, we form the product of the two spectral powers for each scan and average over independent plates,
\begin{equation}
 g^{(2)}(f_1,f_2)=\frac{\mean{I_1(f_1)I_2(f_2)}}
 {\mean{I_1(f_1)}\mean{I_2(f_2)}} .
 \label{eq:g2}
\end{equation}
At $f_2=-f_1$ the conjugate modes give the normalized second moment of a single spectral power, equal to two for a zero-mean circular Gaussian amplitude.

Each receiver coherently collects a single mode with uniform amplitude and phase over a rectangular angular band. Arm~1 spans $q_x/(2\pi)=18$--$33~\mathrm{mm}^{-1}$ and a vertical width of $0.10$~mrad centered at $+0.225$~mrad. For pseudothermal light, arm~2 selects the same band or its inversion through the origin. For holographic thermal light, arm~2 always collects the opposite horizontal band. Its vertical center is $+0.225$~mrad for equal offsets and $-0.225$~mrad for mirror offsets. Since the hologram translates along $x$, reversing the vertical offset in arm~2 restores the conjugacy in Eq.~(\ref{eq:mode}) without changing the nominal Doppler band. For each source we simulate $10{,}000$ independent plates with the same velocity profile and a Gaussian beam of $1/\mathrm e^2$ radius $w=1.20$~mm. At 1.5~kSa/s, each scan yields 384 samples and a bin spacing of 3.91~Hz.

\begin{figure}[htbp]
\centering\includegraphics[width=.664\linewidth]{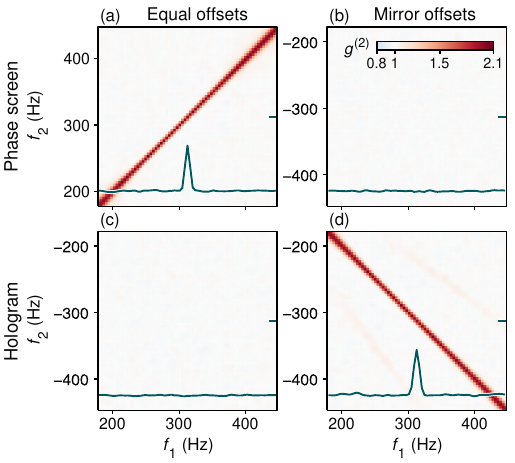}
\caption{Spectral $g^{(2)}(f_1,f_2)$ for equal and mirror offsets. Curves show cuts at $|f_2|=312.5$~Hz (right ticks).}
\label{fig:cor}
\end{figure}

Figure~\ref{fig:cor} compares the two sources over absolute detunings of 180--445~Hz. Uncertainties are jackknife standard errors (Sec.~\ref{sec:speed-comparison}). For pseudothermal light, equal offsets give a ridge along $f_2=f_1$ [Fig.~\ref{fig:cor}(a)]. For holographic thermal light, mirror offsets give a ridge along $f_2=-f_1$ [Fig.~\ref{fig:cor}(d)]. In both cases the paired spectral powers fluctuate together. The opposite slopes reflect two distinct phase relations. By Eq.~(\ref{eq:g2}), $g^{(2)}-1$ is the spectral power covariance divided by $\mean{I_1}\mean{I_2}$. For zero-mean, jointly Gaussian spectral amplitudes, the generalized Siegert relation~\cite{shapiro,cui} gives
\begin{equation}
 \mean{\delta I_1\delta I_2}
 =|\mean{F_1^*F_2}|^2+|\mean{F_1F_2}|^2 ,
 \label{eq:siegert}
\end{equation}
where $F_j=F_j(f_j)$ and $\delta I_j=I_j(f_j)-\mean{I_j(f_j)}$.

The first term in Eq.~(\ref{eq:siegert}) depends on the phase difference. At equal offsets, the two copies of the same pseudothermal mode differ only by the beam splitter phase. The resulting diagonal HBT ridge has a median $g^{(2)}(f,f)$ of $1.999\pm0.009$ [Fig.~\ref{fig:cor}(a)]. At mirror offsets the modes have negligible mutual coherence. The second term vanishes because a common phase shift $\chi$ of all patches leaves the ensemble unchanged but multiplies $\mean{F_1F_2}$ by $\mathrm e^{2\mathrm i\chi}$. The simulated median $g^{(2)}(f,-f)$ is $1.001\pm0.004$ [Fig.~\ref{fig:cor}(b)].

The second term in Eq.~(\ref{eq:siegert}) depends on the phase sum relative to the laser. For holographic thermal light, equal offsets miss the conjugate mode by 0.45~mrad. The two arms still cover opposite Doppler bands, yet the median $g^{(2)}(f,-f)$ is only $0.996\pm0.003$ [Fig.~\ref{fig:cor}(c)]. At mirror offsets, Eq.~(\ref{eq:pair}) fixes the phase sum at opposite detunings, so $\mean{F_1(f)F_2(-f)}=\mean{I_1(f)}$. This is the spectral counterpart of the two-field correlation in Eq.~(1) of Ref.~\cite{ye} (Sec.~\ref{sec:field-moments}). The resulting antidiagonal ridge has a median $g^{(2)}(f,-f)$ of $1.990\pm0.005$ [Fig.~\ref{fig:cor}(d)]. Splitting the $+1$ mode alone would give the same correlation map with $f_2$ reversed [Eq.~(\ref{eq:split-mirror})].

Because Eq.~(\ref{eq:pair}) holds for any common trajectory, acceleration can broaden the spectrum without disrupting the pairing. Repeating the scan at a constant 12~mm/s narrows the rms spectral width of the $+1$ order from 63.0 to 42.7~Hz. Over the detunings retained in both scans, the median $g^{(2)}(f,-f)$ is 1.993 in each (Fig.~\ref{fig:speed-comparison} and Table~\ref{tab:matched-speed}).

\begin{figure}[htbp]
\centering
\includegraphics[width=.74\linewidth]{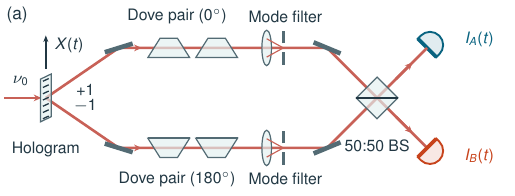}\par
\vspace{2bp}
\includegraphics[width=.74\linewidth]{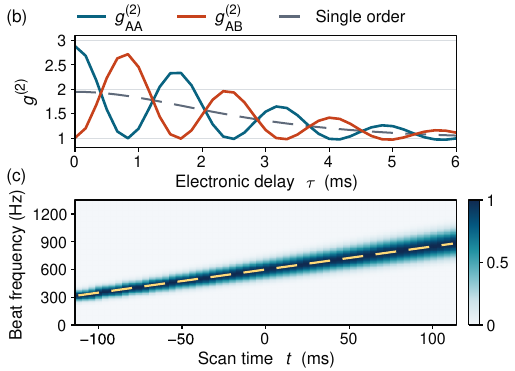}
\captionsetup{width=.94\linewidth}
\caption{Temporal extrabunching and Doppler beating in holographic thermal light. (a) Mirror-inverting interferometer. (b) Temporal correlations at $t=0$. (c) Beat spectrum of $I_A-I_B$. The dashed line marks $2v(t)/(40~\mu\mathrm m)$.}
\label{fig:mz}
\end{figure}

To reveal temporal extrabunching, we let the conjugate orders beat directly against each other in a mirror-inverting Mach--Zehnder interferometer [Fig.~\ref{fig:mz}(a)] adapted from Ref.~\cite{dingmz}. This measurement requires no LO. Two pairs of Dove prisms give a relative image rotation of $180^\circ$, aligning the modes of Fig.~\ref{fig:cor}(d). We match their paths and recombine them at a balanced beam splitter. With fixed phases absorbed into $\psi$ and $\mathcal E_1=\sqrt I\,\mathrm e^{\mathrm i\psi}$, the output powers are
\begin{equation}
 I_{A,B}=\tfrac12|\mathcal E_1\pm\mathcal E_2|^2=I[1\pm\cos(2\psi)] .
 \label{eq:mz}
\end{equation}
Writing $\mathcal E_1=U+\mathrm i V$ in terms of its real quadratures, we obtain $I_A=2U^2$ and $I_B=2V^2$. For a uniform phase independent of $I$, the cosine in Eq.~(\ref{eq:mz}) averages to zero, while its square averages to $1/2$. At zero delay this enhances the normalized second moment of either output by a factor of $3/2$ relative to one order. This is the enhancement found for the spatial peak in Ref.~\cite{dingmz}.

To resolve the temporal structure of this peak, we keep the two spatial modes and optical paths fixed and vary the electronic delay $\tau$. A prime denotes evaluation at $t'=t+\tau$. Replacing the spectral powers in Eq.~(\ref{eq:g2}) by $I_j(t)$ and $I_k(t')$ from the same plate gives $g_{jk}^{(2)}(t,\tau)$ for $j,k\in\{A,B\}$. Since the hologram accelerates, we average over plates at fixed $t$ and $\tau$.

For a jointly circular field, a common phase rotation leaves the two-time statistics unchanged, so $\mean{\mathcal E_1\mathcal E_1'}=0$. With~\mbox{$2U=\mathcal E_1+\mathcal E_1^*$}, the normalized first-order coherence is
\begin{equation}
 \gamma(t,\tau)=\frac{\mean{\mathcal E_1^*\mathcal E_1'}}{\sqrt{\mean{I}\mean{I'}}}
 =\frac{2\mean{UU'}+2\mathrm i\mean{UV'}}{\sqrt{\mean{I}\mean{I'}}}.
 \label{eq:mz-coherence}
\end{equation}
Since $\mean{U^2}=\mean{V^2}=\mean{I}/2$ at each time, Eq.~(\ref{eq:mz-coherence}) identifies $\operatorname{Re}\gamma$ and $\operatorname{Im}\gamma$ as the correlation coefficients of $U$ with $U'$ and $V'$, respectively. For a zero-mean, jointly Gaussian field, the two terms in Eq.~(\ref{eq:siegert}) coincide for real quadratures. For example, $\langle U^2(V')^2\rangle=\langle U^2\rangle\langle(V')^2\rangle+2\langle UV'\rangle^2$. Normalizing by the mean output powers gives (Sec.~\ref{sub:mz-outputs})
\begin{equation}
 g_{AA}^{(2)}=1+2(\operatorname{Re}\gamma)^2,\qquad
 g_{AB}^{(2)}=1+2(\operatorname{Im}\gamma)^2 .
 \label{eq:mz-corr}
\end{equation}
By Eq.~(\ref{eq:mz-corr}), the two correlations at each delay average to the single-order autocorrelation $1+|\gamma|^2$ [dashed curve in Fig.~\ref{fig:mz}(b)]. At zero delay, $\gamma(t,0)=1$, so $g_{AA}^{(2)}=g_{BB}^{(2)}=3$ and $g_{AB}^{(2)}=1$. For a single Doppler component, a quarter-cycle delay exchanges the quadratures, so the cross correlation peaks as the autocorrelation reaches its minimum.

We simulate direct detection for the same $10{,}000$ realizations. At the final I/Q sample, the upper edge of the receiver band, $q_x/(2\pi)=33~\mathrm{mm}^{-1}$, gives a nominal signal--LO beat frequency of 606~Hz [Fig.~\ref{fig:setup}(c)]. Beating the two orders against each other extends the band to 1.21~kHz, so we sample the interferometer outputs at 6~kSa/s. At the scan center ($t=0$), the zero-delay values are 2.88 for $AA$ and 1.01 for $AB$, compared with 1.95 for a single order [Fig.~\ref{fig:mz}(b)]. At equal offsets, the zero-delay autocorrelation decreases from 2.88 to 1.96, confirming the importance of spatial conjugacy for temporal extrabunching (Fig.~\ref{fig:mz-check}(b) and Table~\ref{tab:mz}). For mirror offsets, the autocorrelation falls to 1.00 and the cross correlation rises to 2.72 at $\tau=0.83$~ms. For pseudothermal light, recombining two copies of one mode gives no doubled Doppler beat, whereas recombining mirror modes produces a beat without temporal extrabunching (Figs.~\ref{fig:screen-mz} and~\ref{fig:mz-flip}).

A pair at $\nu_0\pm f$ beats at $2|f|$. For a locally symmetric band centered at $f$, $\gamma\simeq\mu(\tau)\mathrm e^{-\mathrm i2\pi f\tau}$ with a real envelope $\mu$. The excess correlations in Eq.~(\ref{eq:mz-corr}) then oscillate as $\cos^2(2\pi f\tau)$ and $\sin^2(2\pi f\tau)$ within the common envelope $2\mu^2$. For the $40~\mu$m reference period, $f=300$~Hz at the scan center. Half a beat period, $1/(4|f|)=0.83$~ms, matches the first cross-correlation maximum. The spread of Doppler shifts reduces the contrast at longer delays.

Using two-photon counting in a Michelson interferometer, Boitier \emph{et al.} resolved extrabunching in SPDC twin beams on the 100-fs scale and observed beating away from degeneracy~\cite{boitier}. Here the small Doppler splitting sets a millisecond time scale. Linear interpolation of the simulated data gives $g_{AA}^{(2)}>2$ over a 0.78-ms interval around zero delay [Fig.~\ref{fig:mz}(b)]. The peak can thus be resolved electronically with fixed optical paths.

Figure~\ref{fig:mz}(c) tracks the beat spectrum as the hologram accelerates. In each 32-ms Hann window, we normalize the beat spectrum of $I_A-I_B=2\operatorname{Re}(\mathcal E_1^2)$ to its peak. From $t=-80$ to $+80$~ms, the speed doubles from 8 to 16~mm/s and the beat centroid rises from 406 to 809~Hz, nearly halving the characteristic period. The autocorrelations at these times show that the interval around zero delay with $g_{AA}^{(2)}>2$ narrows from 1.20 to 0.56~ms (Sec.~\ref{sub:mz-beat}).

In summary, a translating random hologram produces frequency anticorrelation from a single laser line. At mirror positions in the two diffraction orders, spectral powers at opposite detunings fluctuate together even as the hologram accelerates. In our simulations, both sources produce Doppler beats in the same mirror-inverting interferometer, but only holographic thermal light exhibits temporal extrabunching. Faster translation increases the frequency separation and narrows the millisecond peak. Classical field conjugacy fixes the frequency sum at $2\nu_0$ without entangling the two orders (Sec.~\ref{sec:quantum}). Together, frequency anticorrelation and temporal extrabunching extend the correspondence between holographic thermal light and entangled photon pairs from the spatial to the time--frequency domain.

\FloatBarrier
\par\Needspace{7\baselineskip}\medskip
\begingroup\small
\par\smallskip\noindent\textbf{Funding.}\enspace We wish to acknowledge the support of the National Natural Science Foundation of China (12504411, 12274037), the Basic and Applied Basic Research Foundation of Guangdong Province (2026A1515011704), and the Fundamental Research Funds for the Central Universities.

\par\smallskip\noindent\textbf{Disclosures.}\enspace The authors declare no conflicts of interest.

\par\smallskip\noindent\textbf{Data Availability Statement.}\enspace Simulation data underlying the results presented in this paper are not publicly available at this time but may be obtained from the authors upon reasonable request.
\par\endgroup

\Needspace{8\baselineskip}
\pdfbookmark[0]{References}{references}
\begingroup
\small
\setlength{\parskip}{0pt}
\setlength{\emergencystretch}{2em}

\endgroup

\clearpage
\renewcommand{\runningtitle}{Supplementary material}
\begingroup
\fontsize{10.5pt}{12.65pt}\selectfont
\setlength{\abovedisplayskip}{7pt plus 2pt minus 2pt}
\setlength{\belowdisplayskip}{7pt plus 2pt minus 2pt}
\setlength{\intextsep}{9pt plus 2pt minus 2pt}
\captionsetup{font=small,skip=4pt}
\titlespacing*{\section}{0pt}{13pt plus 2pt minus 2pt}{5pt}
\titlespacing*{\subsection}{0pt}{8pt plus 1pt minus 1pt}{3pt}
\titlespacing*{\paragraph}{0pt}{6pt plus 1pt minus 1pt}{.55em}
\pdfbookmark[0]{Supplementary material}{supplement}
\setcounter{section}{0}
\setcounter{equation}{0}
\setcounter{figure}{0}
\setcounter{table}{0}
\renewcommand{\thesection}{S\arabic{section}}
\renewcommand{\thesubsection}{\thesection.\Alph{subsection}}
\renewcommand{\theequation}{S\arabic{equation}}
\renewcommand{\thefigure}{S\arabic{figure}}
\renewcommand{\thetable}{S\arabic{table}}
\renewcommand{\theHsection}{supp.\arabic{section}}
\renewcommand{\theHsubsection}{\theHsection.\arabic{subsection}}
\renewcommand{\theHequation}{supp.\arabic{equation}}
\renewcommand{\theHfigure}{supp.\arabic{figure}}
\renewcommand{\theHtable}{supp.\arabic{table}}
\begin{center}
  \LARGE\bfseries\color{ink}Supplementary material
\end{center}
\noindent\textbf{Overview.}\enspace Reversing one frequency axis maps the Hanbury Brown--Twiss (HBT) correlation of a single diffraction order onto the frequency anticorrelation of the two conjugate orders. We reconstruct the spectra from simulated photodiode signals and quantify how illumination, collection, motion and laser coherence affect the spectral widths and correlations. In a mirror-inverting interferometer, holographic thermal light and conventional pseudothermal light both exhibit Doppler beats, but only holographic thermal light exhibits temporal extrabunching. The two diffraction orders remain separable despite their fixed frequency sum.

\Needspace{7\baselineskip}
\section{From hologram motion to spectral correlations}\label{sec:field-moments}

\paragraph*{Binary phase gratings.}
The hologram has $80\times64$ square cells of side $\xi=120~\mu$m, each divided into 60 strips of width $a_{\rm pix}=2~\mu$m [Fig.~\ref{fig:mask}(c)]. In cell $n$ we draw the period $d_{p,n}$ and phase $\phi_n$ independently and uniformly from $[32,48]~\mu$m and $[0,2\pi)$. At strip center $x_\ell=(\ell+1/2)a_{\rm pix}$, measured from the left edge, the transmission is
\begin{equation}
 t_{H,n}(x_\ell)=\mathcal B\!\left(\frac{2\pi x_\ell}{d_{p,n}}+\phi_n\right),\qquad
 \mathcal B(u)=
 \begin{cases}
 +1,&0\leq u<\pi,\\
 -1,&\pi\leq u<2\pi ,
 \end{cases}
 \label{eq:binary-phase}
\end{equation}
where $\mathcal B$ is $2\pi$-periodic and the two signs denote phase delays of 0 and $\pi$. A displacement $\Delta x$ changes $\phi_n$ by $-2\pi\Delta x/d_{p,n}$, so a uniform phase is equivalent to a uniform fringe origin within one period (Sec.~\ref{sec:protocol}). Outside the plate, $t_H=0$.

\paragraph*{Far field of a translating hologram.}
After factoring out the carrier $\ee^{-\ii2\pi\nu_0t}$, we take the incident field at the waist to be real, $E_r(\mathbf r_0)=E_{r0}\ee^{-|\mathbf r_0|^2/w^2}$. All cells move together by $X(t)=X(0)+\int_0^t v(t')\,\dd t'$, where $v(t)$ is the velocity along $x$. With $\widetilde u(\mathbf q)=\int u(\mathbf r_0)\ee^{-\ii\mathbf q\cdot\mathbf r_0}\,\dd^2r_0$, the far-field envelope is
\begin{equation}
\begin{aligned}
 E(\mathbf q,t)
 &=\int E_r(\mathbf r_0)t_H(\mathbf r_0-X(t)\hat{\mathbf x})\,
           \ee^{-\ii\mathbf q\cdot\mathbf r_0}\,\dd^2r_0\\
 &=\int\frac{\dd^2k}{(2\pi)^2}\,\widetilde E_r(\mathbf q-\mathbf k)\,
           \widetilde t_H(\mathbf k)\ee^{-\ii k_x X(t)} .
\end{aligned}
\label{eq:moving-field}
\end{equation}
Each component $\mathbf k$ acquires a detuning $k_xv(t)/(2\pi)$, nominally $\pm v(t)/d_{p,n}$ for the first orders of cell $n$. For a uniform plane wave, $\widetilde E_r(\mathbf q-\mathbf k)=(2\pi)^2E_{r0}\delta^{(2)}(\mathbf q-\mathbf k)$, so each direction selects $\mathbf k=\mathbf q$ (Sec.~\ref{sec:spot}).

\paragraph*{Mean intensity in Figs.~\ref{fig:mask}(a) and~\ref{fig:mask}(b).}
A $\pi$ shift of $\phi_n$ reverses the cell field. The independent fields thus have zero mean and their mean intensities add. We average strip correlations over phase for the fixed $40~\mu$m period and over phase and period for the random array. At $\lambda=633$~nm and $w=1.20$~mm, we sample $\theta_x$ every $0.05$~mrad at $\theta_y=0$. Interpolating the half-maximum crossings gives lobe widths of 4.70 and 6.77~mrad, respectively.

\paragraph*{Projection onto a receiving mode.}
In Fig.~\ref{fig:setup}(c) a lens of focal length $f_{\rm L}$ maps $\mathbf q\simeq(2\pi/\lambda)\boldsymbol\theta$ to $\boldsymbol\rho_j\simeq(\lambda f_{\rm L}/2\pi)(\mathbf q-\mathbf q_{c,j})$ in its back focal plane. For $\mathbf q_{c,2}=-\mathbf q_{c,1}$, mirror points have opposite local coordinates. The aperture and local oscillator (LO) define the mode $A_j$ and its kernel $K_j$,
\begin{equation}
\begin{aligned}
 \mathcal E_j(t)&=\int A_j^*(\mathbf q)E(\mathbf q,t)\,\dd^2q
 =\int E_r(\mathbf r_0)t_H(\mathbf r_0-X(t)\hat{\mathbf x})K_j(\mathbf r_0)\,\dd^2r_0,\\
 K_j(\mathbf r_0)&=\int A_j^*(\mathbf q)\ee^{-\ii\mathbf q\cdot\mathbf r_0}\,\dd^2q .
\end{aligned}
\label{eq:mode-kernel}
\end{equation}

Since $E_r t_H$ is real, $E(-\mathbf q,t)=E^*(\mathbf q,t)$. For $A_2(\mathbf q)=A_1^*(-\mathbf q)$, Eq.~(\ref{eq:mode-kernel}) gives $\mathcal E_2(t)=\mathcal E_1^*(t)$. Only the laser-referenced envelopes have a fixed phase sum. The optical fields retain $\ee^{-\ii4\pi\nu_0t}$ in their product.

\paragraph*{Spatial weighting of the Doppler spectrum.}
For a component with $k_x=\kappa$, the real window $W_T$ gives the spectral response
\begin{equation}
 D_X(f;\kappa)=\int W_T(t)\ee^{\ii2\pi ft-\ii\kappa X(t)}\,\dd t,\qquad
 D_{Vt}(f;\kappa)=\mathcal W_T\!\left(f-\frac{V\kappa}{2\pi}\right),
 \label{eq:traj}
\end{equation}
where $\mathcal W_T(f)=\int W_T(t)\ee^{\ii2\pi ft}\,\dd t$.
Ideal in-phase and quadrature (I/Q) detection with matched delays gives $\widehat{\mathcal E}_j=\mathcal E_j$. Inserting Eq.~(\ref{eq:moving-field}) into Eq.~(\ref{eq:mode-kernel}) and transforming in time yields
\begin{subequations}
\begin{align}
 G_j(\mathbf k)&=\int A_j^*(\mathbf q)\,\widetilde E_r(\mathbf q-\mathbf k)\,\dd^2q ,
 \label{eq:mode-weight}\\
 F_j(f)&=\int W_T(t)\widehat{\mathcal E}_j(t)\ee^{\ii2\pi ft}\,\dd t
 =\int\frac{\dd^2k}{(2\pi)^2}\,\widetilde t_H(\mathbf k)G_j(\mathbf k)D_X(f;k_x).
 \label{eq:mode-spectrum}
\end{align}
The beam and receiving mode set the weight $G_j$ of each component. For $X(t)=v_0t+at^2/2$, its detuning changes at rate $ak_x/(2\pi)$ (Sec.~\ref{sec:spot}).

\paragraph*{Mirror pairing.}
For conjugate modes and real $E_r$, $G_2(-\mathbf k)=G_1^*(\mathbf k)$. Since $t_H$ and $W_T$ are real, $\widetilde t_H(-\mathbf k)=\widetilde t_H^*(\mathbf k)$ and $D_X(-f;-k_x)=D_X^*(f;k_x)$. Reversing $\mathbf k$ in Eq.~(\ref{eq:mode-spectrum}) gives
\begin{equation}
 F_2(-f)=\int\frac{\dd^2k}{(2\pi)^2}\,
 \big[\widetilde t_H(\mathbf k)G_1(\mathbf k)D_X(f;k_x)\big]^*=F_1^*(f),\qquad f=\nu-\nu_0 .
 \label{eq:signed-frequency}
\end{equation}
\end{subequations}
This identity holds for each plate and any common trajectory, including the sampled scans in Eq.~(\ref{eq:dft}).

\paragraph*{Spectral correlations across the ensemble.}
Let $B_{j,n}(f_j;d_{p,n},\phi_n)$ be the contribution of moving cell $n$ to $F_j(f_j)$ in Eq.~(\ref{eq:mode-spectrum}). Shifting $\phi_n$ by $\pi$ changes its sign, so $\mean{B_{j,n}}=0$. For $\delta F_j=F_j-\mean{F_j}$, cell independence gives
\begin{equation}
\begin{aligned}
 P_T(f_1,f_2)&=\mean{\delta F_1(f_1)\,\delta F_2(f_2)}\\
 &=\sum_n\int_{d_{p,\min}}^{d_{p,\max}}\frac{\dd d_p}{d_{p,\max}-d_{p,\min}}
   \int_0^{2\pi}\frac{\dd\phi}{2\pi}\,
   B_{1,n}(f_1;d_p,\phi)B_{2,n}(f_2;d_p,\phi).
\end{aligned}
\label{eq:spectral-pair}
\end{equation}
Here $d_{p,\min}=32~\mu$m and $d_{p,\max}=48~\mu$m. The phase-sensitive moment $P_T$ is the spectral counterpart of the two-field correlation in Eq.~(1) of Ref.~\cite{ye}. Equation~(\ref{eq:signed-frequency}) gives $P_T(f,-f)=\mean{|\delta F_1(f)|^2}$.

\paragraph*{Diagonal and antidiagonal ridges.}
For the spectral powers $I_j=|F_j(f_j)|^2$ in Fig.~\ref{fig:cor}, write $S_j=\mean{I_j}$ and $\delta I_j=I_j-S_j$. For zero-mean jointly Gaussian fields, the generalized Siegert relation~\cite{shapiro,cui} gives
\begin{equation}
 C_I(f_1,f_2)=\mean{\delta I_1\,\delta I_2}
 =\left|\mean{F_1^*(f_1)F_2(f_2)}\right|^2+|P_T(f_1,f_2)|^2,\qquad
 g^{(2)}=1+\frac{C_I}{S_1 S_2}.
 \label{eq:generalized-siegert}
\end{equation}
The first term depends on the phase difference. Splitting one pseudothermal mode gives $F_2(f)=\ii F_1(f)$ and the diagonal HBT ridge in Fig.~\ref{fig:cor}(a). A common phase shift $\chi$ of all screen patches preserves the ensemble and multiplies $P_T$ by $\ee^{2\ii\chi}$, so $P_T=0$. The second term depends on the phase sum relative to the laser. For holographic thermal light it gives the antidiagonal ridge in Fig.~\ref{fig:cor}(d) when the two orders are collected at mirror offsets.

We can also obtain a diagonal ridge from the hologram by splitting its $+1$ mode. Let $I_+(f)$ be the spectral power of this mode in Fig.~\ref{fig:cor}(d). A balanced splitter gives $I_1(f)=I_2(f)=I_+(f)/2$. Collecting its partner in the $-1$ order gives $I_1(f)=I_+(f)$ and $I_2(f)=I_+(-f)$ by Eq.~(\ref{eq:signed-frequency}). The splitting factors cancel upon normalization,
\begin{equation}
 g_{\mathrm{split}}^{(2)}(f_1,f_2)
 =\frac{\mean{I_+(f_1)I_+(f_2)}}{\mean{I_+(f_1)}\mean{I_+(f_2)}}
 =g_{\mathrm{mirror}}^{(2)}(f_1,-f_2).
 \label{eq:split-mirror}
\end{equation}
For any common trajectory, reversing $f_2$ maps the HBT ridge at $f_2=f_1$ onto $f_2=-f_1$ without assuming Gaussian statistics. The ridge height is $\mean{I_+^2(f)}/\mean{I_+(f)}^2$, which equals two for a circular Gaussian mode. At equal offsets [Fig.~\ref{fig:cor}(c)], the 0.45-mrad vertical mismatch suppresses the antidiagonal ridge (Sec.~\ref{sec:collection}).

\Needspace{7\baselineskip}
\section{Coherent readout and frequency selection for the 256-ms scan}\label{sec:speed-comparison}
\paragraph*{Collection geometries in Fig.~\ref{fig:setup}.}
For Figs.~\ref{fig:mask}(d), \ref{fig:cor} and~\ref{fig:mz}, we average the complex field over a rectangle in $(h,s)=\mathbf q/(2\pi)$ with uniform amplitude, constant phase and unit integral. The full widths are $\Delta h=15~\mathrm{mm}^{-1}$ and $\Delta s=(0.10~\mathrm{mrad})/\lambda$. Arm~1 is centered at $(h_c,s_c)$ with $h_c=25.5~\mathrm{mm}^{-1}$ and $s_c=(0.225~\mathrm{mrad})/\lambda$. We use common transverse axes. For conventional pseudothermal light (PTL) [Fig.~\ref{fig:setup}(a)], the optical axes define the origins. After correcting for reflection parity, we center arm~2 at $(h_c,s_c)$ or $(-h_c,-s_c)$. For holographic thermal light (HTL) [Fig.~\ref{fig:setup}(b)], offsets refer to the order centers. Arm~2 is centered at $(-h_c,s_c)$ or $(-h_c,-s_c)$. In each pair the first setting gives equal offsets and the second gives mirror offsets.

For holographic thermal light, the sum of the vertical offsets vanishes at mirror points and reaches 0.45~mrad at equal offsets. At this mismatch, the narrow-angle approximation in Eq.~(\ref{eq:overlap}) predicts an excess correlation of about $8\times10^{-4}$. We evaluate the full overlap for the 0.10-mrad aperture, narrower than the 0.14-mrad half-width in Sec.~\ref{sec:collection}.

For a rectangle centered at $(h_j,s_j)$, integration over the aperture gives
\begin{equation}
 K_j(x,y)=\ee^{-\ii2\pi(h_jx+s_jy)}
 \operatorname{sinc}(\Delta h\,x)\operatorname{sinc}(\Delta s\,y),
 \qquad \operatorname{sinc}(u)=\frac{\sin(\pi u)}{\pi u}.
 \label{eq:continuous-kernel}
\end{equation}
We integrate the illuminated transmission against $K_j$ in laboratory coordinates, mapping each plate point $(x',y')$ to $x=x'+X(t)$ and $y=y'$. For pseudothermal light, the phase screen consists of $12~\mu$m squares with independent phases uniform on $[0,2\pi)$. The beam splitter multiplies the two output fields by $1/\sqrt2$ and $\ii/\sqrt2$.

\paragraph*{Motion and averaging.}
We simulate 10,000 independent plates per source under Gaussian illumination ($w=1.20$~mm). Both receiver settings and both trajectories use the same plates. The controls in Secs.~\ref{sec:spot}--\ref{sec:protocol} use the first 1024. The displacement, velocity and sampling times are
\begin{equation}
 X(t)=v_0t+\tfrac12 at^2,\qquad v(t)=v_0+at,\qquad
 t_n=(n-N/2)/f_s,\quad n=0,\ldots,N-1 .
 \label{eq:matched-motion}
\end{equation}
With $v_0=12$~mm/s, we set $a=0.050~\mathrm{m/s^2}$ for the accelerated scan and $a=0$ for the control. At $f_s=1.5$~kHz, a 256-ms Hann window contains $N=384$ samples with bin spacing $f_s/N\simeq3.91$~Hz. The speed rises from 5.6 to 18.4~mm/s over the window. The last sample precedes its endpoint by $1/f_s$.

\paragraph*{From beat intensities to signed frequencies.}
In each arm of Fig.~\ref{fig:setup}(c), we simulate interference with an LO from the same 633-nm laser. A lossless $90^\circ$ hybrid~\cite{hybrid} mixes the collected field with a real LO amplitude $L_j$. The four output powers at $\beta=0,\pi/2,\pi,3\pi/2$ determine the complex envelope,
\begin{equation}
 H_{j,\beta}=\tfrac14|\mathcal E_j+L_j\ee^{\ii\beta}|^2,\qquad
 \widehat{\mathcal E}_j=\frac{H_{j,0}-H_{j,\pi}+
 \ii(H_{j,\pi/2}-H_{j,3\pi/2})}{L_j}.
 \label{eq:supp-hybrid}
\end{equation}
Each port records the background $(|\mathcal E_j|^2+L_j^2)/4$ plus a beat term $(L_j/2)\operatorname{Re}[\mathcal E_j\ee^{-\ii\beta}]$. For $\mathcal E_j=A\ee^{\ii\varphi-\ii2\pi ft}$ with real $A$, the beat is $(AL_j/2)\cos(2\pi ft+\beta-\varphi)$. Subtracting opposite ports cancels the background. The complex envelope rotates in opposite directions for $+f$ and $-f$.
We transform the balanced records at the times in Eq.~(\ref{eq:matched-motion})
using a normalized periodic Hann window and a positive Fourier exponent,
\begin{equation}
 F_j(f_k)=\sum_{n=0}^{N-1}\frac{1-\cos(2\pi n/N)}{N}
 \widehat{\mathcal E}_j(t_n)\,\ee^{\ii2\pi f_k t_n},\qquad
 f_k=k f_s/N,\quad -N/2\leq k<N/2 .
 \label{eq:dft}
\end{equation}

We compute $I_j(f)=|F_j(f)|^2$ from these reconstructed spectra. Figure~\ref{fig:mask}(d) shows the mean spectra for the records in Fig.~\ref{fig:cor}(d). We use all signed bins to compute the rms widths about the power centroids before selecting frequencies for the correlation maps.

\paragraph*{Doppler shifts and receiver bandwidth.}
The grating periods and scan speeds in Fig.~\ref{fig:mask}(d) give nominal first-order shifts of 117--575~Hz in magnitude. The aperture extends to $33~\mathrm{mm}^{-1}$, corresponding to 606~Hz at the final I/Q sample. The mean powers in the collected modes determine the narrower range in Fig.~\ref{fig:cor}.

\paragraph*{Common frequency range for Fig.~\ref{fig:cor}.}
For each magnitude $f>0$, we use $+f$ in arm~1. In arm~2 we use $+f$ for pseudothermal light at equal offsets [Fig.~\ref{fig:cor}(a)] and $-f$ for Figs.~\ref{fig:cor}(b)--\ref{fig:cor}(d).

To compare the four panels over a common band and exclude weak spectral tails, we require the mean power in each mode at its assigned frequency to exceed 10\% of that mode's peak. This criterion selects 69 consecutive magnitudes $k f_s/N$ for $k=46,\ldots,114$, spanning 179.69--445.31~Hz. The maps and medians use the same bins. The horizontal cuts in Fig.~\ref{fig:cor} lie at $|f_2|=312.5$~Hz ($k=80$).

\paragraph*{Sensitivity to the power threshold.}
Using the same 10,000 records per source, we vary the threshold from 1\% to 20\%. Table~\ref{tab:threshold} gives the median of $g^{(2)}(f,f)$ for Fig.~\ref{fig:cor}(a) and of $g^{(2)}(f,-f)$ for Figs.~\ref{fig:cor}(b)--\ref{fig:cor}(d). As the number of selected magnitudes falls from 92 to 59, the medians stay near two for pseudothermal light at equal offsets and holographic thermal light at mirror offsets. The other two medians stay near one.

\begin{table}[!htbp]
\centering\small
\setlength{\tabcolsep}{3pt}
\begin{tabular*}{\linewidth}{@{\extracolsep{\fill}}rrccccc@{}}
\toprule
 & & & \multicolumn{2}{c}{Conventional pseudothermal light} & \multicolumn{2}{c}{Holographic thermal light} \\
\cmidrule(lr){4-5}\cmidrule(lr){6-7}
Threshold & Bins & $|f|$ (Hz) & (a) Equal & (b) Mirror & (c) Equal & (d) Mirror \\
\midrule
1\% & 92 & 148.44--503.91 & $2.002(5)$ & $1.001(3)$ & $0.996(2)$ & $1.998(6)$ \\
5\% & 77 & 167.97--464.84 & $2.000(7)$ & $1.000(3)$ & $0.995(2)$ & $1.992(4)$ \\
10\% & 69 & 179.69--445.31 & $1.999(9)$ & $1.001(4)$ & $0.996(3)$ & $1.990(5)$ \\
20\% & 59 & 191.41--417.97 & $1.997(9)$ & $1.002(5)$ & $0.995(4)$ & $1.990(7)$ \\
\bottomrule
\end{tabular*}
\caption{Median correlations in Fig.~\ref{fig:cor} at four mean-power thresholds. We use the 10\% threshold in Fig.~\ref{fig:cor}. Parentheses give one jackknife standard error in the last digits.}
\label{tab:threshold}
\end{table}

\paragraph*{Uncertainty and speed comparison.}
Frequency bins in one record can be correlated, so we estimate the uncertainties in Fig.~\ref{fig:cor} by resampling plates. At each threshold we hold the bins fixed and omit each of 16 interleaved groups of 625 plates in turn. If $m_b$ is the median after omitting group $b$ and $\bar m$ the mean of the 16 estimates, the jackknife standard error is $[(15/16)\sum_b(m_b-\bar m)^2]^{1/2}$.

For the speed comparison in Sec.~\ref{sec:speed-control}, the 10\% criterion must hold for both trajectories. This reduces the 69 magnitudes in Table~\ref{tab:threshold} to 46 between 218.75 and 394.53~Hz for both sets of medians in Table~\ref{tab:matched-speed}.

\paragraph*{Numerical integration.}

We use six Gauss--Legendre nodes per hologram strip and ten per phase screen patch along $x$, and eight per row along $y$. Doubling these orders changes each kernel by less than $1.6\times10^{-15}$ of its peak. For the first 32 plates of each source, we also integrate over the aperture by a product midpoint rule. For each trajectory we fix the frequency bins using Eq.~(\ref{eq:continuous-kernel}) for this subset. Across all four geometries and both scans, refining the angular mesh from $64\times2$ to $16{,}384\times512$ reduces the maximum absolute error in $g^{(2)}$ relative to the analytic kernel from $1.57\times10^{-2}$ to $2.32\times10^{-7}$.

\Needspace{7\baselineskip}
\section{Spectral width at a single angle}\label{sec:spot}
\Needspace{5\baselineskip}
\subsection{Beam radius at fixed observation time}
To isolate the effect of beam size on the spectra in Fig.~\ref{fig:mask}(d), we select one direction in the positive order, $q_x/(2\pi)=25~\mathrm{mm}^{-1}$ and $q_y=0$, and hold the speed constant for 128~ms. For each radius, the same 1024 random holograms with periods spanning 32--48~$\mu$m translate along $x$ at $V=12$~mm/s through a stationary beam. The 633-nm laser also supplies the LO.

\paragraph*{Uniform illumination.}
With $X(0)=0$ and uniform illumination of the entire moving plate, substituting $\mathbf u=\mathbf r_0-X(t)\hat{\mathbf x}$ in Eq.~(\ref{eq:moving-field}) gives $E(\mathbf q,t)=E(\mathbf q,0)\ee^{-\ii q_xX(t)}$. The period distribution affects the amplitude $E(\mathbf q,0)$. The time dependence gives a single window-limited line at $Vq_x/(2\pi)=300$~Hz by Eq.~(\ref{eq:traj}).

\begin{figure}[!htbp]
\noindent\begin{minipage}[t]{.545\linewidth}
\vspace{0pt}
\includegraphics[width=\linewidth]{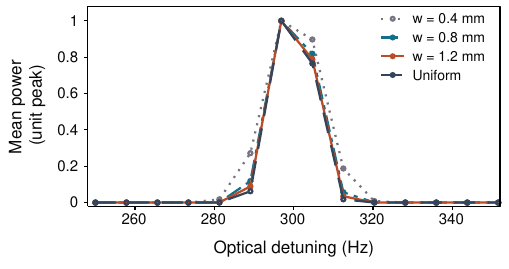}
\captionsetup{hypcap=false}\captionof{figure}{Mean spectra at a single angle in the positive first order, normalized to their respective peaks. Symbols mark the Fourier bins of a 128-ms Hann window.}
\label{fig:spot}
\end{minipage}\hfill
\begin{minipage}[t]{.417\linewidth}
\vspace{0pt}
\centering
{\small\setlength{\tabcolsep}{2pt}
\begin{tabular*}{\linewidth}{@{\extracolsep{\fill}}lrr@{}}
\toprule
$w$ (mm)& HTL & PTL\\
\midrule
0.40 & 6.53 & 6.58\\
0.80 & 5.08 & 5.10\\
1.20 & 4.78 & 4.78\\
Uniform & 4.51 & 4.51\\
\bottomrule
\end{tabular*}\par}
\captionsetup{hypcap=false}\captionof{table}{Single-angle rms widths (Hz) for holographic thermal light (HTL) and conventional pseudothermal light (PTL) at $T=128$~ms and the same speed. Under uniform illumination the power centroid is 300.00~Hz and the nearest bin is 296.875~Hz.}
\label{tab:spot}
\end{minipage}
\end{figure}

\paragraph*{Finite illumination.}
A Gaussian field $E_r=E_{r0}\ee^{-|\mathbf r_0|^2/w^2}$ has $1/\ee^2$ intensity radius $w$. At fixed $\mathbf q$, its transform $\widetilde E_r(\mathbf q-\mathbf k)=\pi w^2E_{r0}\ee^{-w^2|\mathbf q-\mathbf k|^2/4}$ admits a range of grating components $\mathbf k$~\cite{leader77}, each contributing at $f=Vk_x/(2\pi)$. For uncorrelated components with locally flat spatial power density, integrating $|\widetilde E_r|^2$ over $k_y$ and setting $k_x=2\pi f/V$ gives
\begin{equation}
 S_{\rm opt}(f)\ \propto\
 \exp\!\left[-\frac{w^2}{2}
 \left(\frac{2\pi f}{V}-q_x\right)^2\right],
 \qquad \sigma_{\rm spot}\simeq\frac{|V|}{2\pi w}.
 \label{eq:spot}
\end{equation}
For comparison we generate pseudothermal light with 1024 phase screens of $12~\mu$m squares with independent phases uniform on $[0,2\pi)$ (MATLAB Twister seed 20261125). The single-angle widths agree closely at each radius (Table~\ref{tab:spot}). In holographic thermal light the real transmission also enforces conjugacy at opposite angles (Sec.~\ref{sec:field-moments}). The finite observation time broadens both spectra.

\Needspace{5\baselineskip}
\subsection{Observation time and acceleration}
To separate the two contributions to the widths in Table~\ref{tab:spot}, we vary both the beam radius and the record duration. We scan $w$ from 0.20 to 1.20~mm in 0.10-mm steps and include uniform illumination.
For each case we sample 256~ms at 1.5~kHz and apply centered Hann windows of 32
to 256~ms in 16-ms steps. All 180 combinations share the same 1024 holograms and scan
center. During the longest window the plate travels $VT=3.072$~mm.

\paragraph*{Two contributions to the variance.}
For a centered Hann window $W_T(t)=[1+\cos(2\pi t/T)]/2$ on $|t|\le T/2$ and zero
elsewhere, Parseval's identity gives the second moment of its power spectrum,
\begin{equation}
 \sigma_{\rm win}^2=
 \frac{\int |\dd W_T/\dd t|^2\,\dd t}
 {4\pi^2\int |W_T|^2\,\dd t}=\frac{1}{3T^2}.
 \label{eq:window}
\end{equation}
For a locally stationary field, the ensemble-averaged spectrum is the convolution
of the optical and window power spectra. Normalizing each to unit
area and adding their variances gives
\begin{equation}
 \sigma_{\rm obs}\simeq\left[
 \left(\frac{V}{2\pi w}\right)^2+\frac{1}{3T^2}
 \right]^{1/2}.
 \label{eq:total}
\end{equation}
\begin{figure}[!htbp]
\centering
\includegraphics[width=\linewidth]{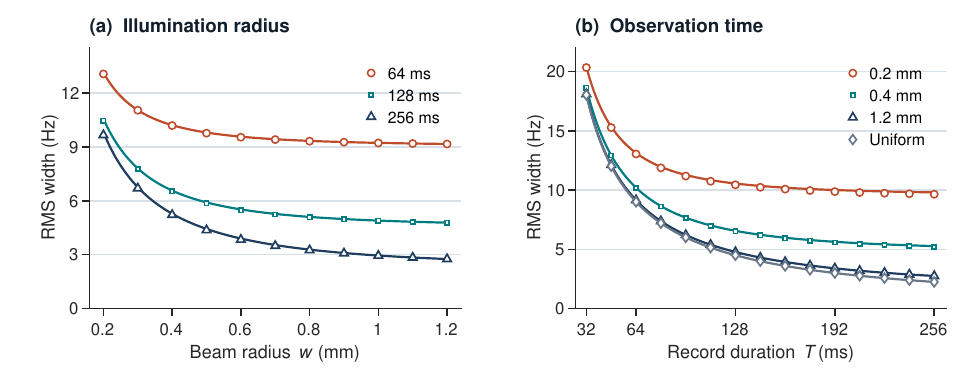}
\caption{Single-angle rms width versus (a) beam radius and (b) record duration. Symbols show simulations of the beat signal. Lines give Eq.~(\ref{eq:total}) with no fitted parameters.}
\label{fig:windows}
\end{figure}

\paragraph*{Crossover time.}
The two terms in Eq.~(\ref{eq:total}) are equal at $T_\times=2\pi w/(\sqrt{3}|V|)$.
At $w=1.20$~mm, $T_\times=363$~ms. For the 128-ms scan, the window contributes
4.51~Hz rms and the beam contributes about 1.59~Hz rms. The two narrowest
curves in Fig.~\ref{fig:spot} therefore nearly coincide. At $w=0.40$~mm,
$T_\times=121$~ms, so the two contributions are comparable at 128~ms.

Doubling $T$ from 128 to 256~ms reduces the simulated width from 4.78 to 2.76~Hz
at $w=1.20$~mm and from 6.53 to 5.22~Hz at $w=0.40$~mm.
The simulated widths agree with Eq.~(\ref{eq:total}) to within 1.65\% in all 180 cases.

\paragraph*{Broadening under acceleration.}
For uniform illumination and $X(t)=v_0t+at^2/2$, the instantaneous frequency
changes at rate $a q_x/(2\pi)$. Applying Parseval's identity to Eq.~(\ref{eq:traj})
adds its variance under the weight $W_T^2$ to the window variance,
\begin{equation}
 \sigma_{\rm chirp}^2=\frac{1}{3T^2}
 +\left(\frac{a q_x T}{2\pi}\right)^2
 \left(\frac{1}{12}-\frac{5}{8\pi^2}\right).
 \label{eq:chirp}
\end{equation}
At $a=0.10~\mathrm{m/s^2}$ and $T=128$~ms, both the prediction and the uniform-beam
simulation give 45.49~Hz rms. The finite beam at $w=1.20$~mm gives 45.47~Hz.

\Needspace{7\baselineskip}
\section{Angular acceptance and spatial matching}\label{sec:collection}
\Needspace{5\baselineskip}
\subsection{Coherent collection over a range of angles}
At constant speed, each angle selects a narrow band centered at $Vq_x/(2\pi)$. We combine $M$ directions at $q_y=0$ with $h_\ell=q_{x,\ell}/(2\pi)>0$ into two mirror modes,
\begin{equation}
 \mathcal E_1(t)=\sum_{\ell=1}^{M}c_\ell E(2\pi h_\ell,0,t),\qquad
 \mathcal E_2(t)=\sum_{\ell=1}^{M}c_\ell^* E(-2\pi h_\ell,0,t),\qquad
 \sum_{\ell=1}^{M}|c_\ell|^2=1.
 \label{eq:collect}
\end{equation}
The LO sets the weights. For holographic thermal light, $\mathcal E_2(t)=\mathcal E_1^*(t)$ for all weights in Eq.~(\ref{eq:collect}).

For $M>1$ we sample $h_\ell$ uniformly from 18 to 33~$\mathrm{mm}^{-1}$, including both endpoints. The paraxial angles span 11.39--20.89~mrad. For $M=16$ the spacing is $1~\mathrm{mm}^{-1}$. We set $c_\ell=1/\sqrt M$ except in case G, where we apply real Gaussian amplitude weights $c_\ell\propto\exp[-(h_\ell-h_c)^2/(2\sigma_h^2)]$ to the 128 directions, with $h_c=25.5~\mathrm{mm}^{-1}$ and $\sigma_h=3.75~\mathrm{mm}^{-1}$. We fix $w=1.20$~mm and $T=128$~ms.

\begin{figure}[!htbp]
\centering
\includegraphics[width=.95\linewidth]{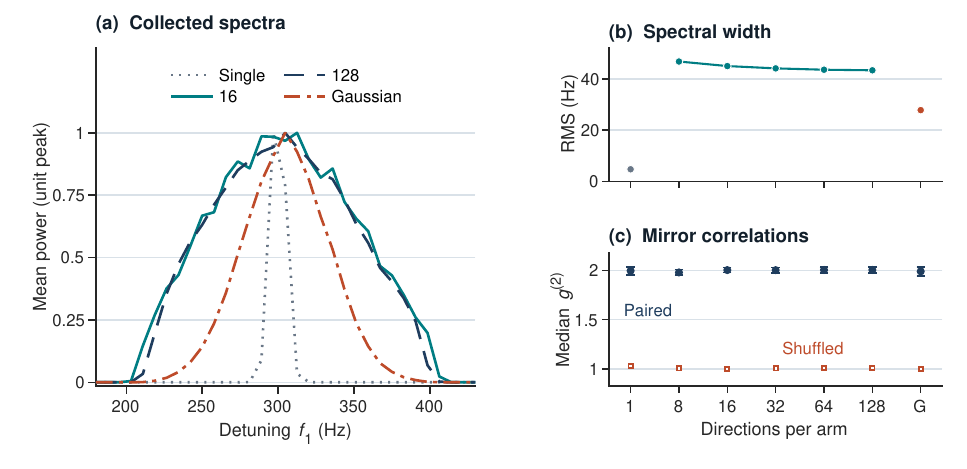}
\caption{Dependence on the collection mode. (a) Individually normalized positive-order spectra. (b) Rms widths of the full spectra. (c) Median $g^{(2)}(f,-f)$ for paired and shuffled records. Error bars give one jackknife standard error for paired records. G denotes Gaussian field weights.}
\label{fig:angles}
\end{figure}

\begin{table}[!htbp]
\centering
\small\setlength{\tabcolsep}{3pt}
\begin{tabular*}{.98\linewidth}{@{\extracolsep{\fill}}lrrrr@{}}
\toprule
Directions per arm & Rms width (Hz) & Bright pairs & Paired median $\pm$ SE & Shuffled median\\
\midrule
1 & 4.78 & 2 & $1.996\pm0.041$ & 1.030\\
8 & 46.73 & 20 & $1.978\pm0.029$ & 1.008\\
16 & 44.96 & 25 & $2.002\pm0.025$ & 1.003\\
32 & 44.06 & 24 & $2.002\pm0.027$ & 1.008\\
64 & 43.54 & 23 & $2.003\pm0.029$ & 1.009\\
128 & 43.32 & 23 & $2.003\pm0.029$ & 1.009\\
128, Gaussian & 27.81 & 15 & $1.989\pm0.045$ & 1.005\\
\bottomrule
\end{tabular*}
\caption{Spectral widths and correlations of bright mirror pairs. The single direction is $h_1=25~\mathrm{mm}^{-1}$. We apply the 10\% power threshold in Sec.~\ref{sec:protocol} separately to each mode.}
\label{tab:angles}
\end{table}

The rms widths for 16 and 64 directions exceed the 128-direction value by 3.8\% and 0.51\%, respectively. Gaussian weighting narrows the spectrum to 27.81~Hz. All modes retain a median mirror correlation near two. The main text uses the continuous aperture of Eq.~(\ref{eq:continuous-kernel}).

\Needspace{5\baselineskip}
\subsection{Sensitivity to vertical misalignment}
Changing the weights preserves conjugacy when the modes remain mirror images. Shifting one receiver vertically changes their overlap at fixed Doppler shifts because the plate moves along $x$. We fix arm~1 at $q_y=0$ and displace arm~2 by $\Delta\theta_y=0$--$0.45$~mrad in steps of $0.025$~mrad. With 16 directions per arm, $w=1.20$~mm and $T=128$~ms, we follow the 25 bright mirror pairs selected at zero offset.

\begin{figure}[!htbp]
\centering
\includegraphics[width=.95\linewidth]{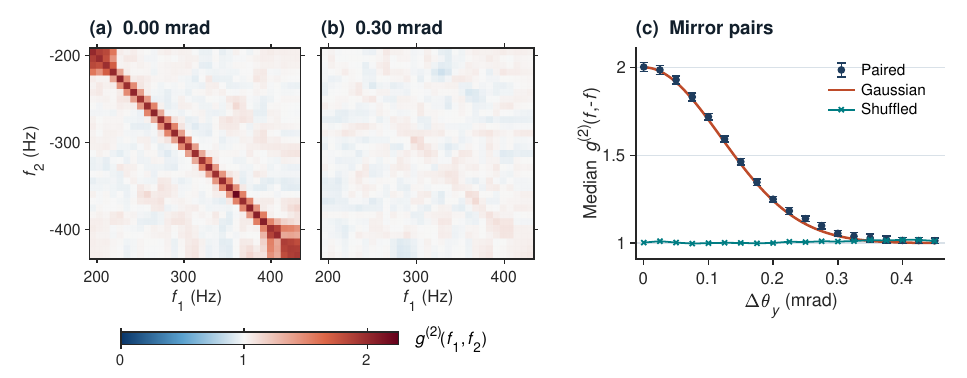}
\caption{Mirror correlations versus vertical offset. (a,b) Spectral correlations at zero offset and 0.30~mrad on a common scale. (c) Median $g^{(2)}(f,-f)$ with one jackknife standard error, the shuffled control, and the Gaussian prediction.}
\label{fig:alignment}
\end{figure}

\paragraph*{Overlap of the two collection modes.}
For $s=\Delta\theta_y/\lambda$, the vertical weight $B_r$ of a row starting at $y_r$ and the squared overlap $R$ are
\begin{equation}
 B_r(s)=\frac{1}{\sqrt{\pi}w}\int_{y_r}^{y_r+\xi}
 \exp[-y^2/w^2-\ii 2\pi sy]\,\dd y,\qquad
 R(s)=\frac{\left|\sum_r B_r(0)B_r(s)\right|^2}
 {\sum_r|B_r(0)|^2\,\sum_r|B_r(s)|^2}.
 \label{eq:rows}
\end{equation}
The rows have independent grating phases and periods drawn from the same distributions. Each row contributes conjugate horizontal amplitudes to the two mirror bins. Thus $R$ is the squared magnitude of the normalized phase-sensitive field moment. For jointly Gaussian fields with negligible phase-insensitive cross correlation~\cite{shapiro}, replacing the row sums by integrals gives
\begin{equation}
 g^{(2)}(f,-f)-1\simeq R(s)\simeq
 \left|\frac{\int\ee^{-2y^2/w^2}\ee^{-\ii 2\pi sy}\,\dd y}
 {\int\ee^{-2y^2/w^2}\,\dd y}\right|^2
 =\exp[-(\pi w\Delta\theta_y/\lambda)^2].
 \label{eq:overlap}
\end{equation}
The discrete and continuous estimates of $R$ differ by less than 0.0007 across the scan. The predicted excess falls by half at $|\Delta\theta_y|=\lambda\sqrt{\ln 2}/(\pi w)=0.140$~mrad. Figure~\ref{fig:alignment}(c) compares this prediction with the correlations obtained from simulated photodiode powers.

\begin{table}[!htbp]
\centering
\small\setlength{\tabcolsep}{3pt}
\begin{tabular*}{.98\linewidth}{@{\extracolsep{\fill}}rrrrr@{}}
\toprule
Offset (mrad) & Power (\%) & Rms width (Hz) & Median $g^{(2)}\pm$ SE & Prediction\\
\midrule
0.00 & 100.0 & 44.96 & $2.002\pm0.025$ & 2.000\\
0.10 & 99.9 & 44.86 & $1.719\pm0.018$ & 1.701\\
0.15 & 99.5 & 44.81 & $1.463\pm0.018$ & 1.450\\
0.20 & 99.5 & 44.76 & $1.250\pm0.015$ & 1.242\\
0.30 & 99.1 & 44.97 & $1.056\pm0.016$ & 1.041\\
0.45 & 96.7 & 45.38 & $1.014\pm0.015$ & 1.001\\
\bottomrule
\end{tabular*}
\caption{Effect of vertical offset on arm~2. Power is the integral of its spectrum relative to the aligned value. The last column gives $1+\exp[-(\pi w\Delta\theta_y/\lambda)^2]$.}
\label{tab:alignment}
\end{table}

At $0.30$~mrad, arm~2 retains 99.1\% of its power while the median falls to 1.056. The mirror correlation is thus much more sensitive to misalignment than the collected power.

\Needspace{7\baselineskip}
\section{Comparison of the two sources at constant speed over 128 ms}\label{sec:protocol}
\Needspace{5\baselineskip}
\subsection{Simulation and statistical estimates}
To compare the two sources at fixed angular acceptance, we use the 16-direction mode of Eq.~(\ref{eq:collect}) for both. The grating design and I/Q convention are the same as for the continuous aperture in Sec.~\ref{sec:speed-comparison}.

\paragraph*{Plate generation and translation.}
For each of 1024 realizations we draw $80\times64$ independent pairs $(d_{p,n},\phi_n)$ from the uniform distributions in Sec.~\ref{sec:field-moments} (MATLAB R2022a, Twister seed 20261120). We sample the binary transmission at the centers of 60 vertical strips of width $a_{\rm pix}=2~\mu$m per square cell and hold it constant within each strip. The design periods vary continuously, while the written edges lie on the strip grid. The same $9.60\times7.68$~mm plate translates throughout each record without wrapping at the edges. At 1.5~kHz and $12$~mm/s it advances by $8~\mu$m per sample. We integrate along $y$ analytically at $q_y=0$ and by 16-point Gauss--Legendre quadrature for the offset scan. Along $x$ we use four points per strip. Comparison with eight points on 16 masks at three off-grid positions gives a relative field error of $1.55\times10^{-13}$.

\paragraph*{Coherent readout.}
We apply the hybrid and temporal transform in Eqs.~(\ref{eq:supp-hybrid}) and (\ref{eq:dft}) with $L_j\simeq0.0688$ in model units. Sampling at 1.5~kSa/s gives 192 samples and a bin spacing of 7.81~Hz. For the split-mode control, one positive-angle mode $E$ of pseudothermal light supplies $E/\sqrt{2}$ and $\ii E/\sqrt{2}$ to the two receivers. For mirror collection we project the two modes separately.

\paragraph*{Pair selection and uncertainty.}
We divide the mean product of spectral powers from the same record by the product of their means. For the 16-direction reference at constant speed, 25 frequency magnitudes in 190--430~Hz satisfy the selection criterion. At both mirror bins the mean power of holographic thermal light and the predicted power of pseudothermal light each exceed 10\% of their respective peaks. The central bin is $39f_s/N\simeq304.69$~Hz. We evaluate arm~2 at $+|f|$ for a split mode and $-|f|$ for mirror modes. In Fig.~\ref{fig:angles} we select frequencies separately for each mode.

For the shuffled control we randomize the record order and shift arm~2 cyclically by one record. For the jackknife we keep the bins fixed and omit each of 16 interleaved groups of 64 masks in turn. For estimates $m_b$ with mean $\bar m$, the standard error is $[(15/16)\sum_b(m_b-\bar m)^2]^{1/2}$.

\paragraph*{Effective number of cells.}
At the scan center, let $I=|\mathcal E_1(0)|^2$ denote the instantaneous intensity of the collected mode. We compute $N_{\rm eff}=(\sum_n b_n)^2/\sum_n b_n^2$, where $b_n$ denotes the incident power on a cell or the variance of its detected field. Integrating over the continuous periods and origins gives the probabilities of 1920 distinct written patterns. We use these unequal probabilities to calculate the cell moments and sum the independent fourth cumulants. At $w=1.20$~mm the predicted normalized instantaneous intensity moment for 16 directions agrees with the simulated $2.00\pm0.06$.

\begin{table}[!htbp]
\centering
\small\setlength{\tabcolsep}{3pt}
\begin{tabular*}{.98\linewidth}{@{\extracolsep{\fill}}rrrrr@{}}
\toprule
$w$ (mm) & Incident & Detected, one angle & Detected, 16 angles & $\mean{I^2}/\mean{I}^2$, 16 angles\\
\midrule
0.40 & 35.96 & 35.50 & 12.28 & 1.920\\
0.80 & 140.67 & 140.22 & 32.09 & 1.969\\
1.20 & 315.21 & 314.75 & 74.87 & 1.987\\
\bottomrule
\end{tabular*}
\caption{Effective cell counts and normalized instantaneous intensity moment at $t=0$.}
\label{tab:cells}
\end{table}

\Needspace{5\baselineskip}
\subsection{Single-mode splitting and mirror collection}
The two sources have nearly identical single-angle widths (Table~\ref{tab:spot}). We now compare their spectral correlations for the same 128-ms Hann window, $V=12$~mm/s and $w=1.20$~mm. For each of 1024 phase screens, we either split one mode or collect the mirror modes of Eq.~(\ref{eq:collect}).

The phase screen has transmission $t_{\rm scr}(\mathbf r_0)=\ee^{\ii\varphi_{\rm scr}(\mathbf r_0)}$. We assign each square patch an independent uniform phase on $[0,2\pi)$. With patch spacing $d=12~\mu$m, one $120~\mu$m hologram cell spans $10\times10$ patches. The central spatial-frequency band of the lattice extends to $1/(2d)=41.67~\mathrm{mm}^{-1}$, beyond the largest collected $|q_x|/(2\pi)=33~\mathrm{mm}^{-1}$, so lattice replicas lie outside the receiver bands. Translation multiplies each spatial Fourier component by $\ee^{-\ii k_x X(t)}$, giving the same Doppler shift $k_x V/(2\pi)$ as for holographic thermal light.

\begin{figure}[!htbp]
\centering
\includegraphics[width=.95\linewidth]{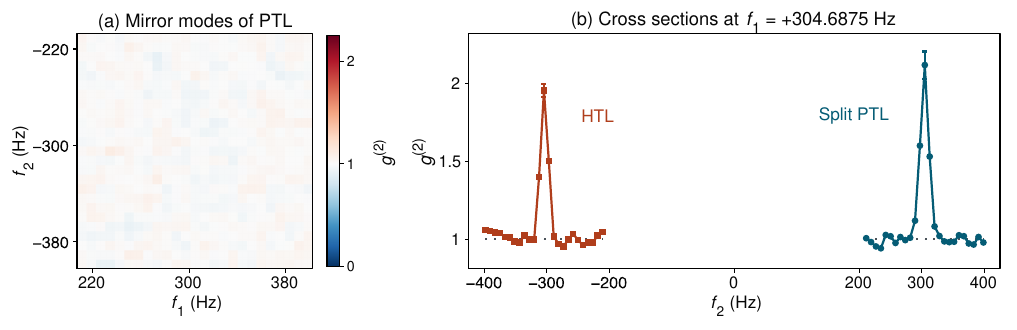}
\caption{Spectral correlations at constant speed over 128~ms. (a) Mirror modes of conventional pseudothermal light (PTL). (b) Cuts at $f_1=+304.69$~Hz for a split PTL mode and the two orders of holographic thermal light (HTL). Error bars give one jackknife standard error.}
\label{fig:hbt-controls}
\end{figure}

For pseudothermal light, the invariance under a common phase shift of all patches implies that the phase-sensitive moment $P_T$ in Eq.~(\ref{eq:spectral-pair}) vanishes. The mirror modes also have negligible ordinary mutual coherence. Their powers exceed 10\% of the respective peaks in opposite frequency bands, with no common signed frequency above threshold. Pairing opposite detunings across these bands gives a median $g^{(2)}(f,-f)=1.011\pm0.012$ over the 25 selected pairs [Fig.~\ref{fig:hbt-controls}(a)].

Splitting one pseudothermal mode restores the HBT peak at equal detunings. At the central $f_1$ in Fig.~\ref{fig:hbt-controls}(b), the peak reaches $2.12\pm0.09$ at $f_2=+304.69$~Hz. The two orders of holographic thermal light give $1.95\pm0.04$ at $f_2=-304.69$~Hz. Across all 25 pairs the respective ridge medians are $2.017\pm0.031$ and $2.002\pm0.025$. Shuffling the records in one arm lowers the HTL median to 1.003.

\Needspace{7\baselineskip}
\section{Effect of acceleration on spectra and correlations}\label{sec:speed-control}
\Needspace{5\baselineskip}
\subsection{Matched scans over 256 ms}
The constant-speed results in Fig.~\ref{fig:hbt-controls} and the accelerated scan in Fig.~\ref{fig:cor} differ in duration and collection mode. To isolate the effect of acceleration, we repeat the 256-ms scan at a constant 12~mm/s. We keep the plates, receiver modes and I/Q acquisition fixed [Fig.~\ref{fig:speed-comparison} and Table~\ref{tab:matched-speed}].

\begin{figure}[!htbp]
\centering
\includegraphics[width=.95\linewidth]{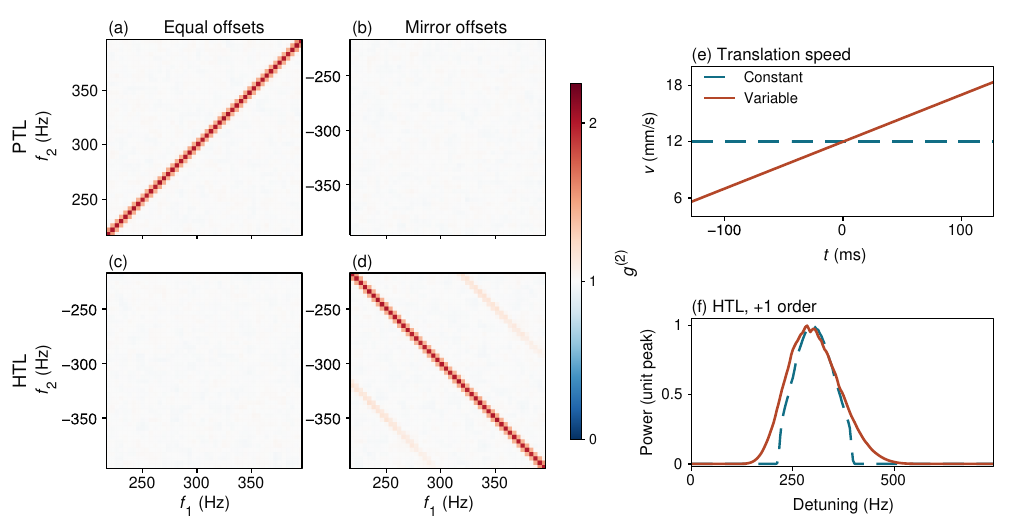}
\caption{Constant-speed comparison with Fig.~\ref{fig:cor}. Conventional pseudothermal light (PTL) at (a) identical and (b) opposite positions after beam splitting. Holographic thermal light (HTL) at (c) equal and (d) mirror offsets in opposite orders. (e) Sampled velocities. (f) Mean positive-order spectra normalized to their respective peaks.}
\label{fig:speed-comparison}
\end{figure}

\begin{table}[!htbp]
\centering\small
\begin{tabular}{lcc}
\toprule
Source and mode selection & Variable speed & Constant speed\\
\midrule
Conventional pseudothermal light, same position & $1.994\pm0.009$ & $2.007\pm0.006$\\
Conventional pseudothermal light, opposite positions & $1.003\pm0.005$ & $0.999\pm0.004$\\
Holographic thermal light, equal offsets & $0.995\pm0.004$ & $1.001\pm0.004$\\
Holographic thermal light, mirror offsets & $1.993\pm0.006$ & $1.993\pm0.007$\\
\bottomrule
\end{tabular}
\caption{Median $g^{(2)}$ over 46 common frequency magnitudes along $f_2=f_1$ for pseudothermal light at identical positions and $f_2=-f_1$ otherwise. Errors give one standard error from the 16-group jackknife.}
\label{tab:matched-speed}
\end{table}

At $V=12$~mm/s the nominal shifts $V/d_{p,n}$ have a density proportional to $f_{\rm D}^{-2}$ over 250--375~Hz. The diffraction envelope of each finite cell has its first zero $V/\xi=100$~Hz from the center. Acceleration increases the rms width of the positive-angle spectrum from 42.67 to 62.99~Hz for holographic thermal light and from 50.89 to 68.50~Hz for pseudothermal light.

Both ridges persist across the 46 frequency magnitudes common to the two scans (Table~\ref{tab:matched-speed}). Restricting the variable-speed data to this subset shifts the median along the HTL mirror ridge from 1.990 in Fig.~\ref{fig:cor}(d) to 1.993.

\Needspace{5\baselineskip}
\subsection{Single-angle broadening and mirror correlations over 128 ms}

For comparison with Sec.~\ref{sec:spot}, we shorten the window to 128~ms and use $v_0=12$~mm/s and $a=0.10~\mathrm{m/s^2}$ in Eq.~(\ref{eq:matched-motion}). The $N=192$ samples span speeds of 5.60--18.33~mm/s. At $w=1.20$~mm and $q_x/(2\pi)=25~\mathrm{mm}^{-1}$ the rms width increases from 4.78~Hz at constant speed to 45.47~Hz under acceleration. Coherently combining 16 directions gives widths of 44.96 and 64.74~Hz, respectively.

\begin{figure}[!htbp]
\centering
\includegraphics[width=.95\linewidth]{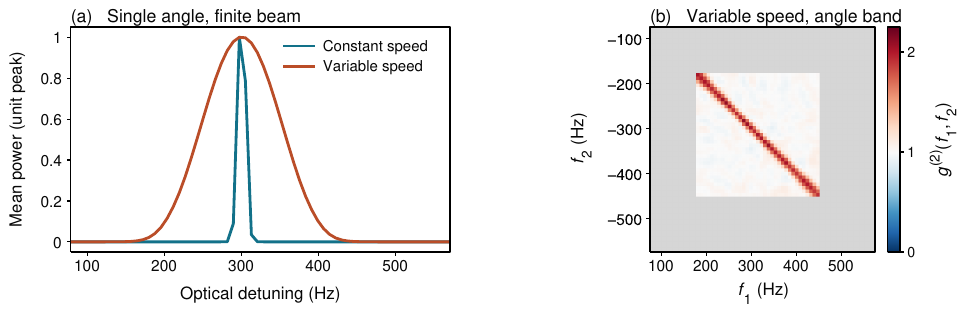}
\caption{Holographic thermal light under constant acceleration over 128~ms. (a) Mean single-angle spectra with and without acceleration. (b) Two-frequency $g^{(2)}$ for opposite orders under acceleration, with 16 directions per mode. Gray bins have mean power below 10\% of the corresponding arm peak.}
\label{fig:accelerated-reference}
\end{figure}

The 35 bright mirror pairs in the accelerated scan give a median $g^{(2)}(f,-f)$ of 1.996, falling to 0.998 after shuffling. A reproducible trajectory can also correlate bins away from the ridge. For a single direction under uniform illumination, each realization multiplies the same chirped waveform by a random complex amplitude. The spectral powers across the chirp then fluctuate together.

\paragraph*{Scan duration and spectral width.}
The two accelerated scans span the same nominal speed range. Halving the duration and doubling the acceleration keeps $aT$ fixed. For a uniformly illuminated single direction, the chirp contribution to the variance in Eq.~(\ref{eq:chirp}) stays constant while the window contribution quadruples. The shorter scan also replaces the continuous band with discrete directions. Table~\ref{tab:matched-speed} isolates the effect of acceleration by holding both duration and collection geometry fixed.

\paragraph*{Optical detuning and electrical bandwidth.}
At the largest accepted spatial frequency $h=33~\mathrm{mm}^{-1}$, the nominal signal--LO beat frequency is $h v(t)$. Sampling each quadrature at 1.5~kSa/s in Eq.~(\ref{eq:dft}) resolves these beats in the 256-ms scan. The two first orders beat against each other at twice this frequency, so the interferometer simulation in Sec.~\ref{sec:mz} uses 6~kSa/s. Section~\ref{sec:linewidth-control} examines how receiver bandwidth and integration time affect the signal--LO beat.

\Needspace{7\baselineskip}
\section{Detection bandwidth, laser linewidth and signal--LO delay}\label{sec:linewidth-control}

The nominal signal--LO beat band in the 256-ms scan extends to 606~Hz. As an example, consider a receiver with a 700-Hz passband, antialias filtering and a sampling rate of 4~kSa/s per quadrature. A 0.20-ms rectangular integration retains 96.8\% of the beat amplitude at 700~Hz. The integration time sets this attenuation, whereas the record duration sets the frequency spacing.

Even within the passband, unequal signal and LO delays reduce the coherent beat power for a laser of finite linewidth. Let $\tau_{S,j}$ and $\tau_{L,j}$ denote the signal and LO group delays relative to a common time origin. After phase calibration and alignment of the signal records, Eq.~(\ref{eq:supp-hybrid}) gives the instantaneous output $Y_j(t)=\mathcal E_j(t)\ee^{\ii\epsilon_j(t)}$, where $\epsilon_j(t)=\phi_{\rm L}(t-\tau_{S,j})-\phi_{\rm L}(t-\tau_{L,j})$ is the laser phase difference between the two emission times~\cite{kantner}. Equal delays cancel the phase noise. For a Lorentzian linewidth $\Delta\nu_L$ (FWHM), the Wiener phase increment over $u$ has variance $2\pi\Delta\nu_L |u|$. With $\Delta\ell_{g,j}=c(\tau_{S,j}-\tau_{L,j})$, the coherent fraction of beat power is $|\mean{\ee^{\ii\epsilon_j}}|^2=\exp[-2\pi\Delta\nu_L|\Delta\ell_{g,j}|/c]$~\cite{richter}.

For the linewidth simulations we return to the 128-ms, 16-direction reference in Sec.~\ref{sec:protocol} ($V=12$~mm/s, 1.5~kSa/s). We test 32 combinations of linewidth and signal--LO group path mismatch. Both receivers have the same mismatch. We integrate each of the four hybrid-port powers over eight motion substeps per 0.667-ms exposure, difference opposite ports and add independent receiver noise to the balanced records. With matched paths the median spectral signal-to-noise ratio is 20~dB across the 25 bright reference bins.

Each substep lasts much longer than the optical delay. For unequal delays we approximate the two substep-averaged phase factors by jointly Gaussian variables. Their means and quadrature covariances follow from the common Wiener phase process. For two linewidth and path mismatch combinations (10~MHz with 18~m and 30~MHz with 30~m), we resolve the optical delay directly in 2048 simulated phase histories per case. The resulting variances agree with the predictions to within 4.4\%.

\begin{figure}[!htbp]
\centering
\includegraphics[width=.95\linewidth]{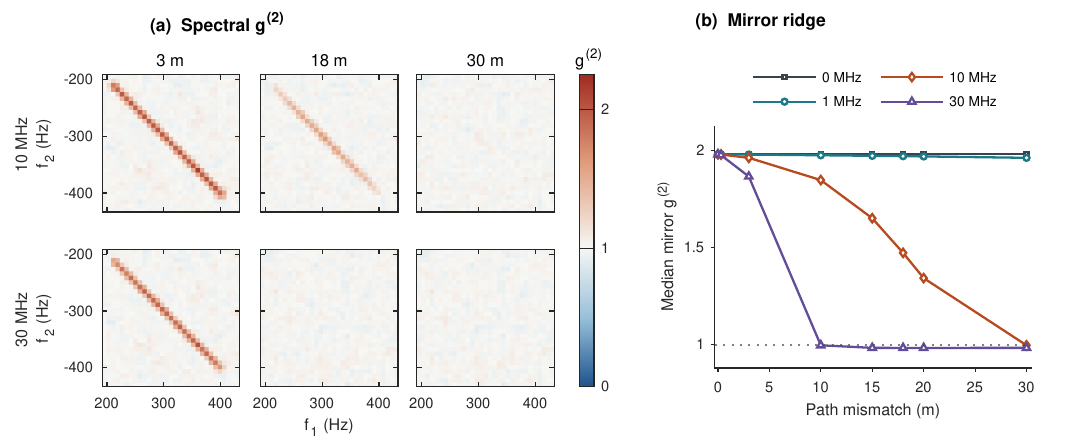}
\caption{Laser linewidth and equal signal--LO path mismatches at constant speed. (a) Selected frequency-resolved $g^{(2)}$ maps on a common color scale. (b) Median over the same 25 bright mirror pairs at all settings. The dotted line marks independent spectral powers.}
\label{fig:linewidth-control}
\end{figure}

Retaining at least 90\% of the coherent beat power requires $\Delta\nu_L[\mathrm{MHz}]\,|\Delta\ell_{g,j}|[\mathrm m]\leq5.03$. The effect on $g^{(2)}$ depends on how much coherent signal remains above the receiver noise.

With matched paths the median $g^{(2)}(f,-f)$ is $1.979\pm0.027$. At 10~MHz it falls to $1.650\pm0.025$, $1.472\pm0.026$ and $0.997\pm0.014$ at 15, 18 and 30~m, respectively (one jackknife standard error). Matching one receiver and retaining 18~m in the other gives $1.687\pm0.023$. At 10~MHz and 30~m each arm retains 0.19\% of its coherent beat power. Removing receiver noise restores the median to 1.998.

At 10~MHz and 18~m we compute the Pearson correlation of the two spectral powers for each pair of opposite detunings. The median over 25 pairs is $0.462\pm0.022$. For equally strong conjugate circular Gaussian signals with independent Gaussian receiver noise of equal power, the coefficient is approximately $[K/(1+K)]^2$, where $K$ is the spectral signal-to-noise ratio after coherent loss. A coefficient of 0.5 requires $K\simeq2.41$.

\Needspace{7\baselineskip}
\section{Temporal extrabunching of recombined conjugate orders}\label{sec:mz}

\Needspace{5\baselineskip}
\subsection{Output intensities and temporal correlations}\label{sub:mz-outputs}
We now recombine the two orders directly, without an LO. Ding \emph{et al.}~\cite{dingmz} observed spatial extrabunching by superposing opposite far-field points. To study its temporal counterpart, we follow one such pair as the hologram translates [Fig.~\ref{fig:mz}(a)]. Each order travels along one arm of a Mach--Zehnder interferometer. Two Dove prisms per arm equalize the reflection counts. A $90^\circ$ rotation of one prism relative to its partner rotates the image by $180^\circ$. After correction for reflection parity, identical spatial filters select one coherent mode each, centered at $(h_c,s_c)$ and $(-h_c,-s_c)$ in the original planes (Sec.~\ref{sec:speed-comparison}). Our numerical projection includes this image rotation. The modes are conjugate because the illuminated transmission is real (Sec.~\ref{sec:field-moments}).

\paragraph*{Output quadratures.}
We assume matched polarizations, equal propagation delays and a lossless balanced combiner. The fixed relative phase $\alpha$ includes the beam-splitter phases. Averaging the power over an optical cycle eliminates the common laser carrier. With $\mathcal E_1=\sqrt{I}\,\ee^{\ii\psi}$, $\mathcal E_2=\mathcal E_1^*$ and $Z=\ee^{-\ii\alpha/2}\mathcal E_1=U+\ii V$, where $U$ and $V$ are real, the output powers are
\begin{equation}
 \begin{aligned}
 I_{A,B}&=\tfrac12|\mathcal E_1\pm\ee^{\ii\alpha}\mathcal E_2|^2
         =I[1\pm\cos(2\psi-\alpha)],\\
 I_A&=2U^2,\qquad I_B=2V^2,\qquad I_A+I_B=2I .
 \end{aligned}
 \label{eq:mz-out}
\end{equation}
Each detector measures a squared quadrature. For a circular field the phase is uniform at fixed $I$, so the interference term averages to zero. Its square increases the second moment at both ports, giving rise to extrabunching for thermal input statistics.

\paragraph*{Electronic delay.}
With the optical paths fixed, we pair the simulated powers at $t$ and $t'=t+\tau$ for each plate and average over plates. Since the hologram accelerates, we retain the time origin in both the intensity correlation and the first-order coherence,
\begin{equation}
 g_{jk}^{(2)}(t,\tau)=
 \frac{\mean{I_j(t)I_k(t')}}{\mean{I_j(t)}\mean{I_k(t')}},
 \qquad
 \gamma(t,\tau)=\frac{\mean{Z^*(t)Z(t')}}{\sqrt{\mean{I(t)}\mean{I(t')}}}.
 \label{eq:mz-norm}
\end{equation}
Here $j,k\in\{A,B\}$, and $g_+^{(2)}$ denotes the autocorrelation of the intensity $I$ in the uncombined positive order. At $\tau=0$, averaging the cosine and its square in Eq.~(\ref{eq:mz-out}) gives, for any circular field,
\begin{equation}
 g_{AA}^{(2)}=g_{BB}^{(2)}=\tfrac32 g_+^{(2)},\qquad
 g_{AB}^{(2)}=\tfrac12 g_+^{(2)},\qquad
 g_+^{(2)}=\frac{\mean{I^2}}{\mean I^2}.
 \label{eq:mz-factors}
\end{equation}
The factors in Eq.~(\ref{eq:mz-factors}) also describe the spatial measurement of Ref.~\cite{dingmz}. An input moment just below two thus gives a cross correlation just below unity even when each output exhibits bunching.

\paragraph*{Gaussian quadrature correlations.}
Joint circularity of the zero-mean field implies $\mean{Z(t)Z(t')}=0$. The normalized correlations of $U(t)$ with $U(t')$ and $V(t')$ then equal $\operatorname{Re}\gamma$ and $\operatorname{Im}\gamma$, respectively. For zero-mean jointly Gaussian real variables $u,v$, the fourth moment is $\mean{u^2v^2}=\mean{u^2}\mean{v^2}+2\mean{uv}^2$. Applying this identity to the quadratures in Eq.~(\ref{eq:mz-out}) for a jointly circular Gaussian field gives
\begin{equation}
 g_{AA}^{(2)}=g_{BB}^{(2)}=1+2(\operatorname{Re}\gamma)^2,\qquad
 g_{AB}^{(2)}=g_{BA}^{(2)}=1+2(\operatorname{Im}\gamma)^2 .
 \label{eq:mz-gaussian}
\end{equation}

\paragraph*{Correlation oscillations.}
If the speed varies little over the delay and the local spectrum is symmetric about $f_{\rm D}$, we can write $\gamma\simeq\mu(\tau)\ee^{-\ii2\pi f_{\rm D}\tau}$ with real $\mu$. Equation~(\ref{eq:mz-gaussian}) then reduces to
\begin{equation}
 g_{Ak}^{(2)}\simeq 1+\mu^2(\tau)[1\pm\cos(4\pi f_{\rm D}\tau)] .
 \label{eq:mz-local}
\end{equation}
The upper and lower signs correspond to $k=A$ and $k=B$, respectively. For $f_{\rm D}=300$~Hz the first minimum in the autocorrelation and maximum in the cross correlation occur near $1/(4f_{\rm D})=0.83$~ms. The finite spectral width reduces the contrast at longer delays. We use the full time-dependent fields to calculate the correlations during acceleration.

\Needspace{5\baselineskip}
\subsection{Direct detection and sampling}\label{sub:mz-readout}
We repeat the 256-ms accelerated scan in Eq.~(\ref{eq:matched-motion}) with the same 10,000 independent holograms, $w=1.20$~mm, $\lambda=633$~nm and the continuous mode integrals of Eq.~(\ref{eq:continuous-kernel}). At each time step we superpose the two fields at $\alpha=0$ and simulate ideal time-resolved detection of both output powers without an LO [Fig.~\ref{fig:mz-check}(a)]. The nominal beat band extends to $2(33~\mathrm{mm}^{-1})(18.4~\mathrm{mm/s})\simeq1.21$~kHz. To resolve the fastest beats, we increase the sampling rate from the 1.5~kSa/s used for the individual I/Q signals to 6~kSa/s (1536 points per record).

At the scan center ($t=0$, $v=12$~mm/s), we evaluate 73 delays from $-6$ to $+6$~ms in steps of $1/6$~ms. Figure~\ref{fig:mz}(b) shows the nonnegative delays. At $\tau=5/6$~ms, $g_{AA}^{(2)}$ falls to 0.997 and $g_{AB}^{(2)}$ rises to 2.716. Selecting equal offsets by moving arm~2 to $(-h_c,s_c)$ as in Fig.~\ref{fig:cor}(c) suppresses extrabunching at port $A$ throughout the scan [Fig.~\ref{fig:mz-check}(b) and Table~\ref{tab:mz}].

\begin{table}[!htbp]
\centering\small
\begin{tabular}{lcc}
\toprule
Zero-delay observable & Scan center & Mean over the scan\\
\midrule
Uncombined $+1$st order & $1.948\pm0.021$ & $1.955\pm0.003$\\
Mirror offsets, $AA$ & $2.881\pm0.035$ & $2.933\pm0.004$\\
Mirror offsets, $BB$ & $2.899\pm0.046$ & $2.933\pm0.004$\\
Mirror offsets, $AB$ & $1.006\pm0.019$ & $0.978\pm0.001$\\
Equal offsets, $AA$ & $1.964\pm0.019$ & $1.933\pm0.002$\\
\bottomrule
\end{tabular}
\caption{Zero-delay ($\tau=0$) intensity moments at the scan center ($t=0$) and averaged over all 1536 times after normalization at each time. Uncertainties are one jackknife standard error.}
\label{tab:mz}
\end{table}

\begin{figure}[!htbp]
\centering
\includegraphics[width=.95\linewidth]{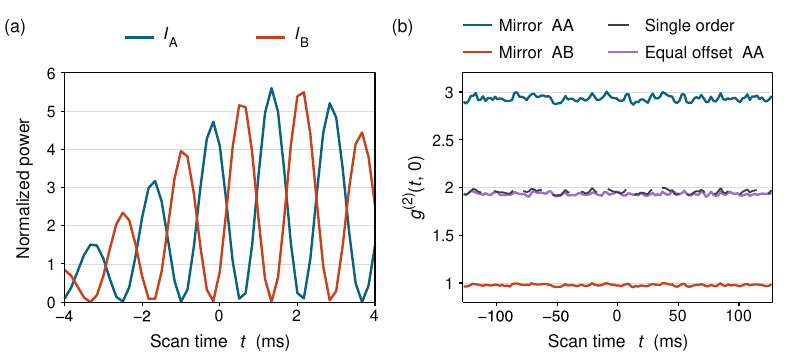}
\caption{Direct detection at the interferometer outputs. (a) Powers for realization 8 of holographic thermal light, both divided by the single-order mean $\mean{I(0)}$. (b) Zero-delay correlations across the scan. Each point averages 12 separately normalized samples in a 2-ms interval. The equal-offset control uses the modes of Fig.~\ref{fig:cor}(c).}
\label{fig:mz-check}
\end{figure}

For each jackknife replicate we omit one of 16 interleaved groups of 625 complete scans and recompute the numerator and denominator in Eq.~(\ref{eq:mz-norm}). The scan means for $AA$ and $AB$ divided by the single-order moment are 1.500 and 0.500, respectively, to three decimal places. The shifts from 3 and 1 follow from the input moment of 1.955 in Eq.~(\ref{eq:mz-factors}).

\Needspace{5\baselineskip}
\subsection{Beat spectrum and speed dependence}\label{sub:mz-beat}
Subtracting the output powers cancels the common intensity in Eq.~(\ref{eq:mz-out}) and isolates the interference term. Expanding the field locally as $\mathcal E_1(t)=\sum_m b_m\ee^{-\ii2\pi f_m t}$ gives
\begin{equation}
 D(t)=I_A-I_B=2\operatorname{Re}\!\left[\ee^{-\ii\alpha}\mathcal E_1^2(t)\right]
 =2\operatorname{Re}\!\left[\ee^{-\ii\alpha}
 \sum_{m,n}b_m b_n\ee^{-\ii2\pi(f_m+f_n)t}\right].
 \label{eq:mz-difference}
\end{equation}
A component at $\nu_0+f_m$ beats with one at $\nu_0-f_n$. The terms with $m=n$ oscillate at $2|f_m|$. Cross terms can contribute at the same frequency, so a single beat can arise from several pairs of optical frequencies. The I/Q readout in Fig.~\ref{fig:setup}(c) resolves the two signed detunings separately. Boitier \emph{et al.}~\cite{boitier} measured temporal oscillations of combined twin beams in a Michelson interferometer. Here the mechanical Doppler shifts allow us to resolve the oscillations electronically by direct detection.

\paragraph*{Time-resolved beat spectrum.}
To track the beat during acceleration [Fig.~\ref{fig:mz}(c)], we compute a local spectrum of the power difference $D_r$ for each plate $r$. Let $n_c$ index the window center. We use $R=10{,}000$ plates, $f_s=6$~kHz, a periodic Hann window of $L=192$ points (32~ms) and a transform length $M=384$. At $f_k=k f_s/M$ the ensemble-averaged one-sided power spectral density is
\begin{equation}
 \begin{aligned}
 P_D(t_c,f_k)&=\frac{c_k}{R f_s\sum_\ell w_\ell^2}
 \sum_{r=1}^R\left|\sum_{\ell=-L/2}^{L/2-1}
 w_\ell D_r(t_{n_c+\ell})\,\ee^{-\ii2\pi k\ell/M}\right|^2,\\
 w_\ell&=\tfrac12[1+\cos(2\pi\ell/L)],\qquad t_c=t_{n_c},\qquad 0\le k\le M/2 .
 \end{aligned}
 \label{eq:mz-psd}
\end{equation}
The factor $c_k$ equals one at zero and the Nyquist frequency and two elsewhere. We advance the window by 24 samples (4~ms). Zero-padding gives a 15.625-Hz grid for an inverse window duration of 31.25~Hz. We normalize each of the 57 plotted columns to its peak and calculate the centroid from the unscaled spectrum up to 3~kHz,
\begin{equation}
 \bar f_D(t_c)=\frac{\sum_{k=0}^{M/2} f_k P_D(t_c,f_k)}{\sum_{k=0}^{M/2} P_D(t_c,f_k)} .
 \label{eq:mz-centroid}
\end{equation}
At window centers $-80$, 0 and $80$~ms, the centroids are 405.7, 608.0 and 809.3~Hz. The dashed curve for the central design period of $40~\mu$m gives 400, 600 and 800~Hz. The small offsets reflect the weights of all frequency pairs in Eq.~(\ref{eq:mz-difference}).

\paragraph*{Speed dependence of the extrabunching peak.}
At speeds of 8, 12 and 16~mm/s, the reciprocal centroids give characteristic beat periods of 2.46, 1.64 and 1.24~ms, respectively. The duration of extrabunching also depends on the correlation envelope in Eq.~(\ref{eq:mz-local}). We therefore evaluate $g_{AA}^{(2)}(t_c,\tau)$ from the same 10,000 records using Eq.~(\ref{eq:mz-norm}). At fixed $t_c$ we vary the delay in steps of $1/6$~ms and linearly interpolate the nearest crossings of $g_{AA}^{(2)}=2$ on each side of zero, allowing for asymmetry under acceleration. The peak stays above two for 1.20, 0.78 and 0.56~ms, respectively.

\paragraph*{Numerical consistency.} At every fourth direct sample we reconstruct both fields from the hybrid outputs used to compute Figs.~\ref{fig:cor}(c) and~\ref{fig:cor}(d). The resulting $I$, $I_A$, $I_B$ and $I_{A,\mathrm{equal}}$ agree with the direct records to within $3\times10^{-15}$ of their respective maxima. We also evaluate Eq.~(\ref{eq:mz-psd}) as a quadratic form of the second-moment matrix of the windowed time samples at each Fourier frequency. The two spectra differ by less than $6\times10^{-16}$ of the peak at every frequency.

\Needspace{7\baselineskip}
\section{Interferometric controls with pseudothermal light}\label{sec:mz-controls}

\Needspace{5\baselineskip}
\subsection{Conventional interferometer with a split input mode}
To separate the effect of recombination from that of conjugacy, we first send two copies of a single pseudothermal mode through a conventional Mach--Zehnder interferometer [Fig.~\ref{fig:screen-mz}(a)]. The input $\mathcal E(t)$ is the mode in Fig.~\ref{fig:cor}(a). Both splitters are balanced, and the arms have equal group delays, matched polarizations and identical image orientations. For $I=|\mathcal E|^2$ and fixed relative phase $\alpha$ including the splitter phases, the output powers are
\begin{equation}
 I_{A,B}(t)=\tfrac14\left|\mathcal E(t)\pm\ee^{\ii\alpha}\mathcal E(t)\right|^2
 =\tfrac12(1\pm\cos\alpha)I(t).
 \label{eq:screen-mz-ports}
\end{equation}
Varying $\alpha$ produces complementary fringes in the mean powers [Fig.~\ref{fig:screen-mz}(b)]. At fixed $\alpha$ both outputs follow the same intensity fluctuations. For two illuminated ports the constant factors cancel in Eq.~(\ref{eq:mz-norm}) at every electronic delay $\tau$,
\begin{equation}
 g_{AA}^{(2)}(t,\tau)=g_{AB}^{(2)}(t,\tau)=g_{BB}^{(2)}(t,\tau)=g_{\mathrm{in}}^{(2)}(t,\tau).
 \label{eq:screen-mz-g}
\end{equation}
At equal delays this identity holds for any split mode, including one diffraction order of holographic thermal light. A perfectly dark port has no normalized correlation.

\paragraph*{Numerical comparison.}
We simulate direct detection of pseudothermal light at 6~kSa/s for the 10,000 realizations and 256-ms scans of Fig.~\ref{fig:cor}(a). At $\alpha=\pi/3$, $I_A=3I/4$ and $I_B=I/4$. Both correlations start at $1.994\pm0.021$ at $t=\tau=0$ and fall to 1.925 at $\tau=0.83$~ms and 1.005 at 6~ms. At 0.83~ms holographic thermal light gives 0.997 for $AA$ and 2.716 for $AB$ [Fig.~\ref{fig:screen-mz}(c)]. Averaging over the scan as in Sec.~\ref{sec:mz} gives $2.001\pm0.002$ for both zero-delay correlations of pseudothermal light. Every fourth field sample agrees with the I/Q result in Fig.~\ref{fig:cor}(a) to within $2\times10^{-14}$ of the peak amplitude.

\begin{figure}[H]
\centering
\includegraphics[width=.79\linewidth]{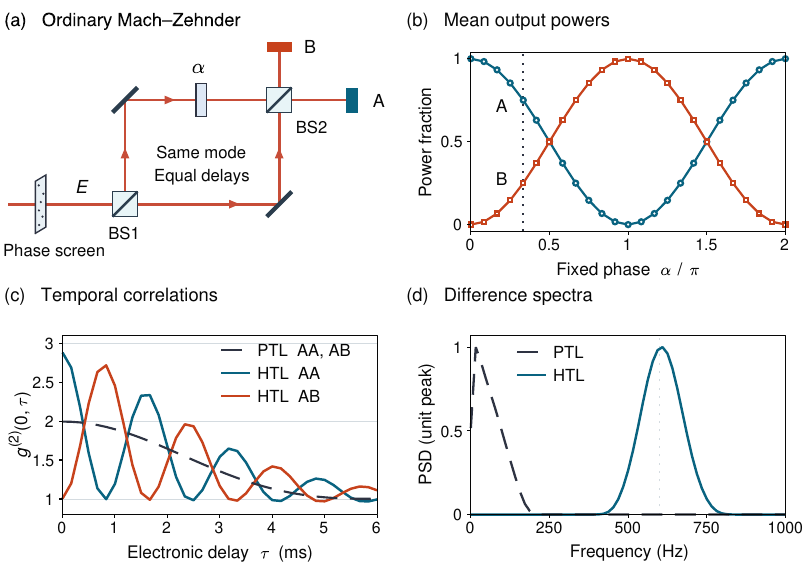}
\caption{(a) Conventional interferometer for pseudothermal light (PTL). (b) Mean power fractions at $t=0$ for 25 phases. (c) At $t=0$ the PTL correlations coincide (dashed line), while those for holographic thermal light (HTL) oscillate out of phase. (d) Spectra of the fluctuating power difference, each normalized to its peak. Dotted lines mark $\pi/3$ in (b) and 600~Hz in (d).}
\label{fig:screen-mz}
\end{figure}

\paragraph*{Difference spectra.}
For two copies of one mode, $D=I_A-I_B=I\cos\alpha$. The common Doppler phase cancels, leaving beats at differences $|f_m-f_n|$ within that mode. The conjugate orders give sums $|f_m+f_n|$ in Eq.~(\ref{eq:mz-difference}). For both geometries we subtract the ensemble mean of $D$ at each time and apply Eq.~(\ref{eq:mz-psd}) in the central 32-ms window. Most of the beat power for the split mode lies near zero, whereas the conjugate orders produce a peak near 609~Hz [Fig.~\ref{fig:screen-mz}(d)].

\Needspace{5\baselineskip}
\subsection{Mirror-inverting interferometer with opposite angular bands}
The conventional interferometer cancels the common Doppler phase. To retain the Doppler beat while changing the source, we replace the hologram in Fig.~\ref{fig:mz}(a) with the moving phase screen. The two arms now collect opposite angular bands. We keep the relative $180^\circ$ image rotation, matched delays and polarizations, and final 50:50 coupler. At $\alpha=0$, the input fields $\mathcal S_\pm$, output powers and difference are
\begin{equation}
 \mathcal S_+=\sum_n w_n\ee^{\ii\varphi_n},\quad
 \mathcal S_-=\sum_n w_n^*\ee^{\ii\varphi_n},\quad
 I_{A,B}=\tfrac12|\mathcal S_+\pm\mathcal S_-|^2,\quad D=2\operatorname{Re}(\mathcal S_+\mathcal S_-^*).
 \label{eq:flip-screen}
\end{equation}
Here $w_n(t)$ integrates the product of the illumination and the receiving kernel over moving patch $n$. Image inversion conjugates the kernel while preserving each random phase $\varphi_n$. The independent phases make $\mean{\mathcal S_+\mathcal S_-}=0$. In an individual record, components at $\nu_0+f_m$ and $\nu_0-f_n$ still beat at $|f_m+f_n|$.

\paragraph*{Upper bound on single-port bunching.}
Each output field is a sum of independent unit phasors with coefficients $c_{A,n}=\sqrt{2}\operatorname{Re}w_n$ or $c_{B,n}=\ii\sqrt{2}\operatorname{Im}w_n$. Averaging over independent uniform phases at fixed time gives
\begin{equation}
 g_{jj}^{(2)}(t,0)=2-
 \frac{\sum_n|c_{j,n}(t)|^4}{\big(\sum_n|c_{j,n}(t)|^2\big)^2}\leq 2,\qquad j=A,B .
 \label{eq:flip-limit}
\end{equation}
The subtraction corrects for double counting when all four patch indices coincide. For holographic thermal light, each detector samples a single squared quadrature [Eq.~(\ref{eq:mz-out})].

\paragraph*{Temporal correlations.}
We use the same 10,000 phase screens as in Fig.~\ref{fig:screen-mz} and the trajectory in Eq.~(\ref{eq:matched-motion}). The arms collect the mirror modes of Fig.~\ref{fig:cor}(b). We sample both output powers directly at 6~kSa/s for 256~ms without an LO. To extend the finite-patch calculation to nonzero delays, let $a_n=c_{j,n}(t)$ and $b_n=c_{k,n}(t+\tau)$. Pairing the independent phase factors as in Eq.~(\ref{eq:flip-limit}) gives
\begin{equation}
 g_{jk}^{(2)}(t,\tau)
 =1+\frac{\left|\sum_n a_n^*b_n\right|^2-\sum_n|a_n b_n|^2}
 {\sum_n|a_n|^2\sum_n|b_n|^2}.
 \label{eq:flip-delay}
\end{equation}
For many contributing patches the subtraction is small. The conjugate spatial weights give the input modes equal mean powers and conjugate field autocorrelations. Let $\gamma_s$ denote the normalized first-order coherence of $\mathcal S_+$. If the mutual coherence of the bands is negligible at each time and across the delay, the normalized output field correlations reduce to $(\gamma_s+\gamma_s^*)/2$ for $AA$ and $(\gamma_s-\gamma_s^*)/2$ for $AB$. Substitution of their squared moduli into Eq.~(\ref{eq:flip-delay}) gives
\begin{equation}
 g_{AA}^{(2)}(t,\tau)\simeq1+(\operatorname{Re}\gamma_s)^2,\qquad
 g_{AB}^{(2)}(t,\tau)\simeq1+(\operatorname{Im}\gamma_s)^2 .
 \label{eq:flip-gaussian}
\end{equation}
A quarter-cycle change in the phase of $\gamma_s$ transfers the excess correlation from $AA$ to $AB$ [Fig.~\ref{fig:mz-flip}(a,b)]. The corresponding terms for holographic thermal light in Eq.~(\ref{eq:mz-gaussian}) carry an additional factor of two. The coherence envelopes of the two sources depend on their respective spectra.

\paragraph*{Correlations at the scan center.}
At zero delay, Eq.~(\ref{eq:flip-delay}) gives $(g_{AA}^{(2)},g_{AB}^{(2)})=(1.999,1.000)$ for the pseudothermal mirror modes. At $5/6$~ms the predicted pair is $(1.000,1.930)$. We also reconstruct the two inputs from the I/Q signals of Fig.~\ref{fig:cor}(b) by removing the known beam-splitter amplitudes and reflection phase. At every fourth direct sample the reconstructed powers at both outputs agree with the simulated records to within $2\times10^{-14}$ of their respective peaks.

\paragraph*{Averaging the beat spectra.}
Because the beat phase varies across realizations, we calculate the power spectrum of the fluctuating difference $D$ for each realization before averaging the spectra.

\begin{figure}[H]
\centering
\includegraphics[width=.96\linewidth]{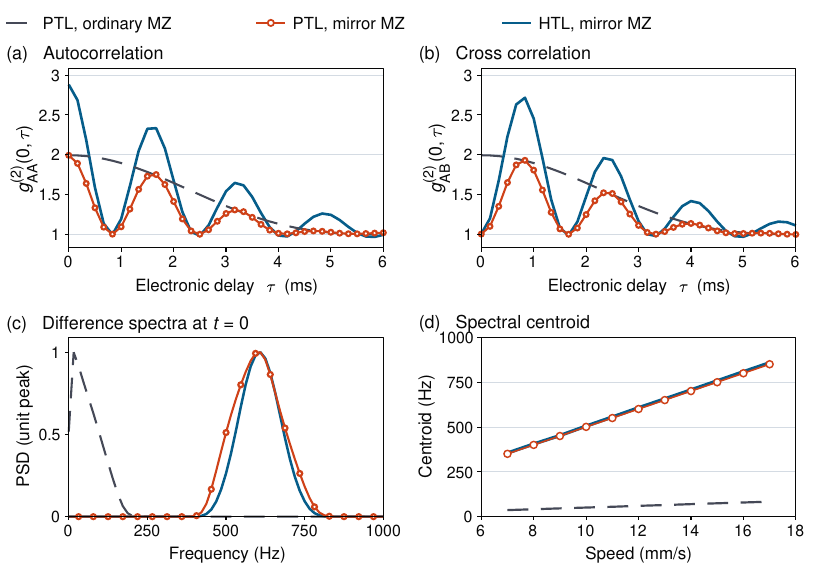}
\caption{Conventional pseudothermal light (PTL) and holographic thermal light (HTL) at the same angular acceptance. (a,b) Intensity autocorrelations and cross correlations at the scan center. (c) Difference spectra in the central 32-ms window, normalized to their respective peaks. (d) Spectral centroids versus speed.}
\label{fig:mz-flip}
\end{figure}

\begin{table}[!htbp]
\centering\small
\begin{tabular}{lcccc}
\toprule
 & \multicolumn{2}{c}{$\tau=0$} & \multicolumn{2}{c}{$\tau=5/6$~ms}\\
\cmidrule(lr){2-3}\cmidrule(lr){4-5}
Source and interferometer & $g_{AA}^{(2)}$ & $g_{AB}^{(2)}$ & $g_{AA}^{(2)}$ & $g_{AB}^{(2)}$\\
\midrule
PTL, ordinary MZ & $1.994\pm0.021$ & $1.994\pm0.021$ & 1.925 & 1.925\\
PTL, mirror MZ & $1.993\pm0.021$ & $1.004\pm0.009$ & 1.002 & 1.930\\
HTL, mirror MZ & $2.881\pm0.035$ & $1.006\pm0.019$ & 0.997 & 2.716\\
\bottomrule
\end{tabular}
\caption{Simulated correlations for pseudothermal light (PTL) and holographic thermal light (HTL) at the scan center, $v=12$~mm/s. Zero-delay uncertainties are one jackknife standard error for the groups in Sec.~\ref{sec:mz}. Both mirror measurements use $\alpha=0$. The ordinary interferometer gives the same normalized correlations for any fixed phase with both ports illuminated.}
\label{tab:flip}
\end{table}

\paragraph*{Beating and extrabunching.}
For the same pseudothermal input, collecting opposite angular bands introduces a Doppler beat and separates the two correlation curves (Table~\ref{tab:flip}). In the mirror-inverting interferometer, both sources give $g_{AB}^{(2)}$ close to unity at zero delay. Only holographic thermal light exhibits extrabunching. The scan averages of the separately normalized zero-delay autocorrelations are $1.998\pm0.002$ for pseudothermal light and $2.933\pm0.004$ for holographic thermal light.

\paragraph*{Speed dependence of the beat.}
After subtracting the ensemble mean of $D$ at each time, we apply Eq.~(\ref{eq:mz-psd}) in 11 windows spaced by 20~ms. At the scan center both mirror spectra peak in the same 609.4-Hz bin [Fig.~\ref{fig:mz-flip}(c)]. As the speed increases from 8 to 16~mm/s, the centroid rises from 401 to 800~Hz for pseudothermal light and from 406 to 809~Hz for holographic thermal light [Fig.~\ref{fig:mz-flip}(d)]. The similar beat frequencies reflect the Doppler separation of the two angular bands. Field conjugacy accounts for both the matching power fluctuations at opposite detunings [Fig.~\ref{fig:cor}(d)] and the enhanced zero-delay peak in Fig.~\ref{fig:mz-flip}(a).

\Needspace{12\baselineskip}
\section{Frequency anticorrelation and frequency entanglement}\label{sec:quantum}

An antidiagonal ridge such as that in Fig.~\ref{fig:cor}(d) can arise from either a separable or an entangled state. Frequency entanglement requires a joint frequency state that cannot be written as a statistical mixture of product states of the two arms.

\paragraph*{Origin of the frequency sum.}
In holographic thermal light the moving grating imparts opposite Doppler shifts to spatial components at $\mathbf k$ and $-\mathbf k$. For mirror collection and a common real window, Eq.~(\ref{eq:signed-frequency}) gives
\begin{equation}
 F_2(-f)=F_1^*(f),\qquad
 (\nu_1,\nu_2)=(\nu_0+f,\nu_0-f),\qquad \nu_1+\nu_2=2\nu_0 .
 \label{eq:sum-htl}
\end{equation}
This symmetry follows from field conjugacy for each hologram, even under acceleration. In spontaneous parametric down-conversion (SPDC), one pump photon supplies the energy of a signal--idler pair~\cite{baek09}. In single-pump spontaneous four-wave mixing (SFWM), two pump photons supply it~\cite{afsharnia}. Energy conservation for a monochromatic pump at $\nu_p$ gives
\begin{equation}
 \nu_s+\nu_i=
 \begin{cases}
 \nu_p & \text{(SPDC)},\\
 2\nu_p & \text{(single-pump SFWM)} .
 \end{cases}
 \label{eq:sum-pairs}
\end{equation}
Equations~(\ref{eq:sum-htl}) and (\ref{eq:sum-pairs}) define lines of slope $-1$. The midpoint is the incident frequency for holographic thermal light and single-pump SFWM, and half the pump frequency for SPDC. The point $f_1=-f_2=312.5$~Hz on the ridge in Fig.~\ref{fig:cor}(d) corresponds to a separation of 625~Hz. The SPDC photons in Ref.~\cite{maclean} were centered at 729 and 827~nm, about 49~THz apart.

\paragraph*{What the ridge measures.}
In Fig.~\ref{fig:cor}(d) opposite detunings have positively correlated spectral powers. Since $I_2(-f)=I_1(f)$ for each realization,
\begin{equation}
 g^{(2)}(f,-f)-1
 =\frac{\mean{\delta I_1(f)\,\delta I_2(-f)}}{\mean{I_1(f)}\mean{I_2(-f)}}
 =\frac{\operatorname{Var}[I_1(f)]}{\mean{I_1(f)}^2}.
 \label{eq:ridge-variance}
\end{equation}
The ridge height is two for a zero-mean circular Gaussian mode. In the simulation the horizontal cut at $f_2=-312.5$~Hz peaks at 1.974 [Fig.~\ref{fig:cor}(d)], and the median along the 69-bin ridge is 1.990 (Table~\ref{tab:threshold}). Both values quantify relative power fluctuations. For a single signal--idler pair, the normalized joint spectral intensity gives a joint probability density in frequency.

\paragraph*{Coherence between two-photon alternatives.}
In SPDC and SFWM, a single pair can occupy a coherent superposition of several energy-matched frequency combinations. A pure two-photon frequency state is entangled if and only if its complex joint spectral amplitude $\Phi(\nu_s,\nu_i)$ cannot be factored as $u(\nu_s)v(\nu_i)$~\cite{zielnicki}. Direct frequency measurements sample $|\Phi|^2$ and are insensitive to relative phases.

Consider two orthogonal signal bins $a,b$ and their matched idler bins $\bar a,\bar b$. With $|A\rangle=|a\rangle_s|\bar a\rangle_i$ and $|B\rangle=|b\rangle_s|\bar b\rangle_i$, compare the entangled state and its fully dephased mixture,
\begin{equation}
 |\Psi\rangle=\frac{|A\rangle+\ee^{\ii\phi}|B\rangle}{\sqrt{2}},\qquad
 \rho_{\rm mix}=\tfrac12\big(|A\rangle\langle A|+|B\rangle\langle B|\big).
 \label{eq:two-bins}
\end{equation}
Both give probability $1/2$ for each matched pair. The coherence $\langle A|\rho|B\rangle$ equals $\ee^{-\ii\phi}/2$ for $|\Psi\rangle$ and zero for $\rho_{\rm mix}$. Projecting each photon onto the equal, in-phase superposition of its two bins gives joint probabilities $(1+\cos\phi)/4$ and $1/4$, respectively~\cite{clementi}. Complementary frequency and arrival-time measurements can also witness entanglement~\cite{maclean}.

\paragraph*{Separability of holographic thermal light.}
With coherent illumination and prescribed motion, linear diffraction produces a product of multimode coherent states with amplitudes $\boldsymbol{\alpha}_r$ and $\boldsymbol{\beta}_r$ for each realization $r$~\cite{jiang}. Averaging over realizations with probabilities $p_r$ gives
\begin{equation}
 \rho_{\rm HTL}=\sum_r p_r
 |\boldsymbol{\alpha}_r\rangle\langle\boldsymbol{\alpha}_r|_1
 \otimes|\boldsymbol{\beta}_r\rangle\langle\boldsymbol{\beta}_r|_2,\qquad
 p_r\geq0,\quad\sum_r p_r=1 .
 \label{eq:htl-state}
\end{equation}
For a given realization $r$, ideal photon counts in the two arms are independent. Their means at opposite detunings fluctuate together as $r$ varies. The nonzero moment $\mean{F_1(f)F_2(-f)}$ reflects the fixed phase sum of the classical envelopes. In Eq.~(\ref{eq:two-bins}), $\langle A|\rho|B\rangle$ quantifies coherence between two alternative photon pairs. The separable mixture in Eq.~(\ref{eq:htl-state}) accounts for both frequency anticorrelation and temporal extrabunching without frequency entanglement.

\clearpage
\endgroup
\end{document}